\documentclass[9pt,twocolumn]{extarticle}
\usepackage[a4paper, textwidth=180mm, textheight=250mm, top=18mm,
  columnsep=6mm, footskip=8mm]{geometry}

\usepackage[T1]{fontenc}
\usepackage[utf8]{inputenc}
\usepackage[english]{babel}
\usepackage{amsmath,amssymb,amsthm}
\usepackage{newtxtext}
\usepackage{newtxmath}
\ifdefined\XeTeXversion
  \usepackage{fontspec}
\else
  \usepackage[scaled=0.92]{helvet}
\fi
\usepackage[scaled=0.95]{zlmtt}
\usepackage{microtype}
\usepackage[dvipsnames]{xcolor}
\usepackage{graphicx}
\usepackage{booktabs}
\usepackage{colortbl}
\usepackage{tabularx}
\usepackage{longtable}
\usepackage{array}
\usepackage{enumitem}
\usepackage{url}
\usepackage{xurl}  
\usepackage[super,sort&compress,comma]{natbib}
\usepackage{caption}
\usepackage{titlesec}
\usepackage{fancyhdr}
\usepackage[hidelinks]{hyperref}
\hypersetup{colorlinks=true, linkcolor=black, citecolor=black, urlcolor={blue!70!black}}

\definecolor{ebanred}{HTML}{B03A2E}

\titleformat{\section}{\sffamily\bfseries\fontsize{11}{13}\selectfont}{}{0pt}{}
\titlespacing*{\section}{0pt}{10pt plus 2pt minus 2pt}{3pt}
\titleformat{\subsection}{\sffamily\bfseries\fontsize{9.5}{11.5}\selectfont}{}{0pt}{}
\titlespacing*{\subsection}{0pt}{8pt plus 2pt minus 2pt}{2pt}
\titleformat{\paragraph}[runin]{\bfseries}{}{0pt}{}
\titlespacing*{\paragraph}{0pt}{3pt plus 1pt}{0.5em}

\DeclareCaptionLabelSeparator{nature}{\,\textbar\ }
\addto\captionsenglish{}  

\newcommand{\firstpagenote}[1]{{\let\thefootnote\relax\footnotetext{#1}}}

\setlist{nosep, leftmargin=*}

\usepackage{marvosym}  
\ifdefined\XeTeXversion
  \providecommand{\faGithub}{}
  \providecommand{\faFilePdf}{}
\else
  \usepackage{fontawesome5}
\fi
\definecolor{githubblack}{HTML}{24292F}  

\usepackage{mathtools}
\usepackage{bm}
\usepackage{algorithm}
\usepackage{algpseudocode}
\algrenewcommand{\algorithmiccomment}[1]{\(\triangleright\)~#1}
\usepackage{multirow}
\usepackage{adjustbox}
\usepackage{verbatim}   
\usepackage{wrapfig}
\usepackage{cleveref}
\theoremstyle{plain}
\newtheorem{theorem}{Theorem}[section]
\newtheorem{proposition}[theorem]{Proposition}

\newtheorem{corollary}[theorem]{Corollary}

\theoremstyle{definition}

\theoremstyle{remark}

\usepackage{float}
\usepackage{placeins}   
\usepackage{setspace}
\usepackage{rotating}   

\definecolor{spblue}{HTML}{00b5ea}
\definecolor{spred}{HTML}{E74C3C}
\definecolor{spgreen}{HTML}{2ECC71}
\definecolor{lightblue}{RGB}{173,216,230}
\definecolor{superlightred}{RGB}{255,204,203}
\definecolor{lightpink}{rgb}{0.98, 0.88, 0.95}
\definecolor{softblue}{RGB}{38, 139, 210}
\definecolor{softgreen}{RGB}{0, 153, 0}

\usepackage{array}

\usepackage{amsmath,amsfonts,bm}

\def\eqref#1{equation~\ref{#1}}

\def\1{\bm{1}}

\DeclareMathAlphabet{\mathsfit}{\encodingdefault}{\sfdefault}{m}{sl}
\SetMathAlphabet{\mathsfit}{bold}{\encodingdefault}{\sfdefault}{bx}{n}

\newcommand{\dd}{\mathrm{d}} 

\usepackage{tikz}
\usetikzlibrary{arrows.meta,positioning,calc}
\definecolor{dbink}{HTML}{1A1A1A}
\definecolor{dbline}{HTML}{B9BFC8}
\definecolor{dbsoft}{HTML}{F4F5F7}
\definecolor{dbblue}{HTML}{E8F0F7}
\definecolor{dbgreen}{HTML}{E9F0EB}
\definecolor{dbred}{HTML}{C0504D}
\definecolor{dbredpale}{HTML}{F8E5E1}
\definecolor{dbgray}{HTML}{8C8C8C}
\definecolor{dbanpale}{HTML}{F8E5E1}

\makeatletter
\newcommand{\xr@lookup}[2]{%
  \@ifundefined{xr@#1@#2}%
    {\textbf{??}\@latex@warning{Cross-document reference `#2' undefined}}%
    {\@nameuse{xr@#1@#2}}}
\newcommand{\sref}[1]{\xr@lookup{S}{#1}}
\newcommand{\mref}[1]{\xr@lookup{M}{#1}}
\newcommand{\xr@def}[3]{\expandafter\gdef\csname xr@#1@#2\endcsname{#3}}
\makeatother

\input{supp_labels}

\crefname{figure}{Fig.}{Figs.}\Crefname{figure}{Fig.}{Figs.}
\crefname{table}{Table}{Tables}\Crefname{table}{Table}{Tables}
\crefname{equation}{equation}{equations}\Crefname{equation}{Equation}{Equations}
\creflabelformat{equation}{(#2#1#3)}
\crefname{algorithm}{Algorithm}{Algorithms}

\graphicspath{{figures/}}
\fancypagestyle{plain}{\fancyhf{}\fancyfoot[R]{\sffamily\footnotesize\bfseries\thepage}}

\newcommand{\aff}[1]{\raisebox{0.6ex}{\fontsize{6.3}{7}\selectfont #1}}

\begin{document}

\twocolumn[{%
\begin{flushleft}
\includegraphics[height=15pt]{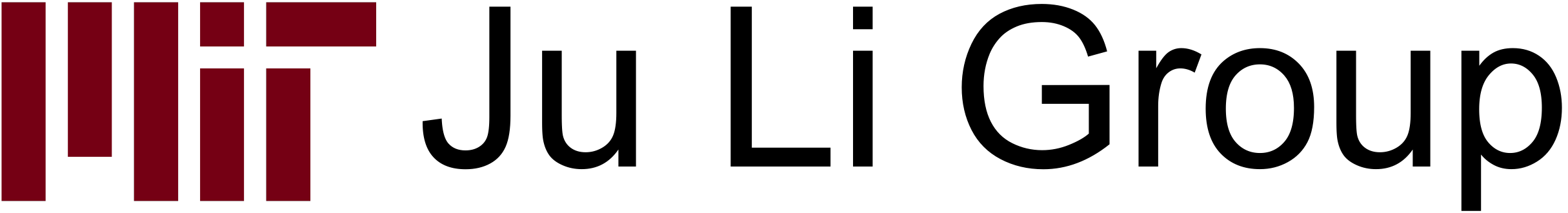}\par
\vspace{3pt}\hrule height 0.6pt\vspace{8pt}
{\sffamily\bfseries\fontsize{21}{24}\selectfont Evolutionary scientific discovery with Decentralized \\[1pt]Belief Agentic Network\par}
\vspace{8pt}\hrule height 0.4pt\vspace{8pt}
\begin{minipage}[t]{0.24\textwidth} 
\sffamily\footnotesize\raggedright
\textbf{Correspondence}\\ yu\_yao@mit.edu\\ liju@mit.edu\\[6pt]
\textbf{Code and data}\\ \href{https://github.com/AI4SciDisc/dban}{\textcolor{githubblack}{\faGithub} DBAN/Code}\\[6pt]
 \textbf{Supplementary Information}\\
  \href{https://github.com/AI4SciDisc/dban/blob/main/supplementary-information.pdf}
  {\textcolor{githubblack}{\faFilePdf} DBAN/SI}\\[6pt]
\end{minipage}\hfill
\begin{minipage}[t]{0.73\textwidth}
{\sffamily\bfseries\fontsize{9.5}{12}\selectfont\raggedright
Yu Yao\aff{1,\Letter}, Jiayi Dong\aff{4}, Chengxi Zhang\aff{3}, Zhenting Qi\aff{3}, Tianyu Wu\aff{3}, Bin Xing\aff{1}, Wenhao He\aff{1}, Athanasios Masouris\aff{2}, Abhirup Patra\aff{2}, Anirban Chandra\aff{2}, Vincent Kowalski\aff{2}, Jae Jin Kim\aff{2}, Detlef Hohl\aff{2}, Hadi Jamali-Rad\aff{2,5,\ddag}, Yilun Du\aff{3,\ddag} \& Ju Li\aff{1,\ddag}\par}
\vspace{9pt}
{\fontsize{10.5}{13.6}\selectfont
In scientific discovery loop, researchers propose hypotheses, obtain feedback from experiments, and revise their hypotheses accordingly. Recent advances in language-model-based multi-agent systems have demonstrated remarkable potential across diverse scientific domains. However, existing approaches predominantly rely on heuristic coordination through natural-language aggregation, debate or voting, without explicitly representing how individual agents evaluate competing hypotheses and revise their judgments in response to experimental evidence. Here we introduce Decentralized Belief Agentic Networks (DBAN), a framework for evolutionary scientific discovery through collective belief coordination. In DBAN, agents independently propose candidate scientific actions and express explicit beliefs over competing candidates. These beliefs are integrated through the closed-form solution of a variational information projection to guide experimental selection, while measured outcomes inform subsequent hypotheses and judgments. Across gene-perturbation design, molecular optimization and scientific computing, DBAN achieves consistently strong performance across heterogeneous model families. We further demonstrate that collective beliefs can preserve valuable hypotheses overlooked by text-based aggregation and prioritize candidate experiments in agreement with previously unseen outcomes. Together, these findings establish belief coordination as a principled mechanism for connecting distributed scientific reasoning with iterative hypothesis selection and experimental refinement, offering a path toward evolutionary scientific discovery.\par}
\end{minipage}
\end{flushleft}
\vspace{10pt}
}]

\firstpagenote{\footnotesize\aff{1}Massachusetts Institute of Technology, Cambridge, MA, USA. \aff{2}Shell. \aff{3}Harvard University, Cambridge, MA, USA. \aff{4}University of California, Los Angeles, Los Angeles, CA, USA. \aff{5}Delft University of Technology, Delft, the Netherlands. \aff{\ddag}These authors jointly supervised this work. \aff{\Letter}e-mail: yu\_yao@mit.edu} 

\noindent In the traditional scientific discovery loop, researchers propose hypotheses, obtain feedback from experiments, and revise their hypotheses accordingly. This process often involves multiple researchers and laboratories, each contributing different expertise, observations and perspectives to the generation and evaluation of competing hypotheses. Recently, artificial intelligence (AI) agents built on large language models (LLMs) have demonstrated promising capabilities across diverse scientific settings, including planning and executing chemical experiments\citep{boiko2023autonomous,bran2024chemcrow}, designing genetic perturbation screens\citep{roohani2025biodiscoveryagent}, collaborating on nanobody design\citep{swanson2025virtual} and therapeutic hypothesis generation\citep{ghareeb2025robin}, assembling measured databases from the published literature\citep{dong2026perovskitenet}, and checking reported claims against measured data before releasing them\citep{yao2026verifiedlab,dong2026mavalm}. Whole research workflows are now wrapped in agentic harnesses\citep{queen2026discoveryagent,liu2026labagent,ma2026harnesstt}, which propose and test physical models of measured data\citep{kleidermacher2026quantum}, coordinate specialist models for molecular design\citep{mostafa2026orchestration}, search hypothesis spaces with evolutionary operators\citep{liu2026hypoevolve,xu2026blindvariation}, annotate single-cell measurements\citep{wang2026cellmaster}, and carry out statistical tests\citep{miao2026fisher}. As these systems evolve from individual agents toward multi-agent collaboration, they raise a natural question: how can multiple agents collectively propose, evaluate and refine scientific hypotheses through experimental feedback?

One possible approach is to coordinate scientific reasoning through a single powerful model or a centralized orchestrator that integrates information from multiple agents. However, such centralized approaches may face several practical challenges in scientific environments. First, scientific tasks often involve different domains and levels of abstraction, such as molecular design, experimental planning and computational analysis. Requiring a single model to reason across these heterogeneous contexts may introduce substantial context-switching demands, potentially affecting its reasoning efficiency and effectiveness; the presentation of a context alone already perturbs how a single model reasons\citep{gupta2026cognitiveload,lei2026inertia}, and competence in one scientific modality does not transfer automatically to another\citep{yao2026morphbench}. Second, scientific discovery increasingly involves distributed instruments, laboratory robots and edge devices with limited computational resources. These environments may not always support large centralized models, motivating collaboration among smaller, specialized agents that can operate closer to experimental workflows. Machine learning has met such constraints before by distributing the computation itself: parameter servers and model-parallel schedulers spread training across machines under bounded inconsistency\citep{wei2013bounded,dai2014parameterserver,lee2013strads,lee2014primitives}, long contexts are partitioned across devices\citep{li2023distflashattn}, inference cost does not follow list price\citep{chen2026pricereversal}, and open model families make local deployment practical\citep{liu2023llm360,liu2026k2horizon}. Third, centralized decision-making may introduce security, reliability and data-sharing concerns. A central orchestrator can become a single point of failure or compromise, while sensitive or proprietary experimental data may not be readily shared across laboratories. These considerations have also motivated distributed learning paradigms such as federated learning\citep{mcmahan2017communication,li2023fednar}, where local models can contribute to collective learning without requiring all raw data to be centralized. Although these challenges do not necessarily imply that decentralized approaches outperform centralized systems, they motivate investigating how agents with different expertise, computational resources and access to information can collaborate effectively in scientific discovery.

Recent language-model-based multi-agent systems have explored different mechanisms for coordinating such agents. Mixture-of-Agents (MoA)\citep{wang2025mixtureofagents} aggregates responses from multiple agents through a central model, while multi-agent debate\citep{10.5555/3692070.3692537,liang-etal-2024-encouraging} allows agents to refine their responses through iterative discussion. Other approaches, including self-consistency and voting\citep{wang2022self,taubenfeld-etal-2025-confidence}, aggregate multiple responses to identify preferred answers, and confidence-weighted consensus weights those responses by how strongly each agent endorses them\citep{yao2025roundtable}. Related systems arrange agents as graphs\citep{yun2026graphofagents}, recursive collaborations\citep{zou2026recursive}, self-organizing teams\citep{pappu2026selforganizing}, open platforms\citep{bianchi2026collective}, and clinical boards\citep{liu2026cerebra}; their collective behaviour has been modelled statistically\citep{el2026physics}, their teamwork measured\citep{wu2026teammates} and the information each agent sees designed\citep{erdogan2026whoshould}. Although these methods have shown promising results, their coordination often relies on heuristic mechanisms such as natural-language aggregation, debate or voting, rather than explicitly representing how individual agents evaluate competing scientific hypotheses. This distinction may be particularly relevant in open-ended scientific discovery, where different agents can propose distinct candidates, agreement does not necessarily indicate scientific validity, and valuable hypotheses may initially receive limited support. Moreover, experimental feedback provides an opportunity to revise not only the hypotheses being considered but also the judgments used to select them. These considerations motivate a belief-based approach to multi-agent scientific collaboration, in which individual assessments of competing hypotheses can be explicitly represented, collectively integrated and informed by subsequent experimental observations.

\begin{figure*}[tp]
\centering
\includegraphics[width=\linewidth]{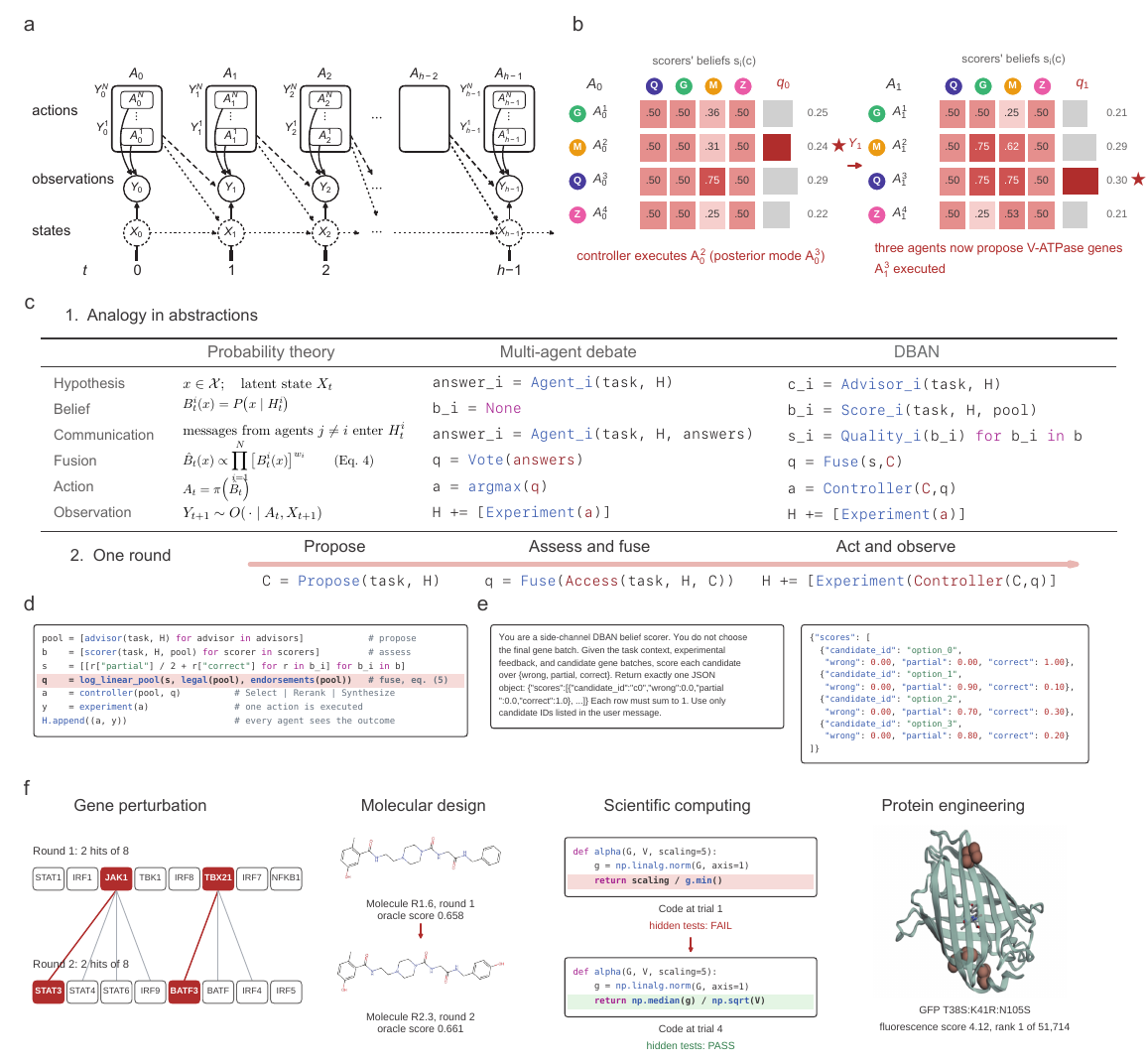}
\caption{\textbf{Collective belief coordination for iterative scientific discovery.}
\textbf{a},~Scientific discovery as a decentralized decision-making process, in which agents reason from partial observations, propose actions and incorporate experimental feedback into subsequent decisions.
\textbf{b},~Evolution of collective scientific beliefs in a recorded gene-perturbation experiment. Agents independently evaluate competing hypotheses, while experimental observations inform subsequent proposals and collective selection.
\textbf{c},~Conceptual comparison of scientific reasoning through multi-agent debate and explicit belief coordination.
\textbf{d},~The DBAN discovery loop, connecting distributed hypothesis generation, collective belief formation, experimental selection and feedback-driven refinement.
\textbf{e},~Elicitation of individual scientific judgments over competing hypotheses, providing the basis for collective belief formation.
\textbf{f},~Illustrative scientific discovery trajectories across gene perturbation, molecular design, scientific computing and protein engineering, highlighting how hypotheses can be explored and refined across different scientific domains. These examples are illustrative and are not the executions used in the main benchmark comparison.}
\label{fig:main1}
\end{figure*}

Probability theory offers a principled framework for representing and updating beliefs under uncertainty. Partially observable Markov decision processes (POMDPs) describe decision-making through beliefs over hidden states that can be updated as observations become available\citep{astrom1965optimal,kaelbling1998planning}. Decentralized POMDPs extend this perspective to multiple agents with different observations\citep{bernstein2002complexity,oliehoek2016concise}, while statistical opinion pooling provides approaches for combining beliefs from multiple sources\citep{genest1986combining}. A complementary line of work keeps such beliefs latent, letting agents exchange continuous belief states and stop when further exchange carries no information\citep{yao2026streamofbelief}. However, directly applying these formulations to language-model-based scientific agents remains challenging, particularly when hypotheses are generated in open-ended spaces and explicit probabilistic representations are not readily available. Here we introduce Decentralized Belief Agentic Networks (DBAN), a multi-agent collaboration framework that coordinates scientific discovery through explicit beliefs over competing candidate actions (\Cref{fig:main1}). In DBAN, agents independently propose candidate scientific actions, such as gene perturbations, molecular designs or computational implementations, and express their beliefs about the candidates proposed by the network. These beliefs are combined through the closed-form solution of a variational information projection, yielding a log-linear opinion pool that guides experimental selection. The resulting experimental outcomes are then incorporated into subsequent rounds of hypothesis generation and evaluation. In this way, DBAN connects distributed hypothesis proposal, collective belief-based selection and experimental feedback within an iterative scientific discovery process. While agents independently form their judgments, candidate pooling, belief fusion and action selection involve shared components, allowing DBAN to coordinate distributed beliefs without requiring fully decentralized execution.

We evaluate DBAN across three scientific domains: gene-perturbation design\citep{roohani2025biodiscoveryagent}, molecular optimization under limited oracle budgets\citep{gao2022pmo,huang2021tdc}, and scientific computing\citep{tian2024scicode}. Across these settings, DBAN demonstrates consistently strong performance, with a heterogeneous network of four open-weight models ranking among the top two methods across all three domains (\Cref{tab:pool_scores}). Beyond overall performance, we examine how collective beliefs influence scientific decisions and relate to experimental outcomes. Recorded decisions suggest that belief coordination can preserve promising hypotheses overlooked by text-based aggregation, while fused beliefs exhibit agreement with previously unseen experimental outcomes (\Cref{fig:main3}). We further examine how experimental feedback informs subsequent candidate generation and how different agent configurations affect collective decision-making (\Cref{fig:main4,fig:main5}). Together, these results suggest that explicit belief coordination may provide a useful mechanism for connecting distributed scientific reasoning with iterative hypothesis selection and experimental refinement, offering a potential direction toward evolutionary scientific discovery.
Our contributions are threefold. First, we formulate multi-agent scientific discovery as an iterative process of distributed hypothesis generation, collective evaluation and experimental feedback, in which individual agents explicitly express their beliefs over competing scientific actions. Second, we introduce Decentralized Belief Agentic Networks (DBAN), a belief-based coordination framework that integrates individual assessments through a variational information projection with a closed-form log-linear opinion pool, providing a principled mechanism for collective action selection. Third, we evaluate DBAN across gene-perturbation design, molecular optimization and scientific computing, demonstrating strong performance across heterogeneous model configurations. Further analyses suggest that collective beliefs can preserve promising hypotheses overlooked by text-based aggregation and exhibit agreement with experimental outcomes unavailable to the agents at decision time.

\begin{figure*}[tp]
\centering
\includegraphics[width=\linewidth]{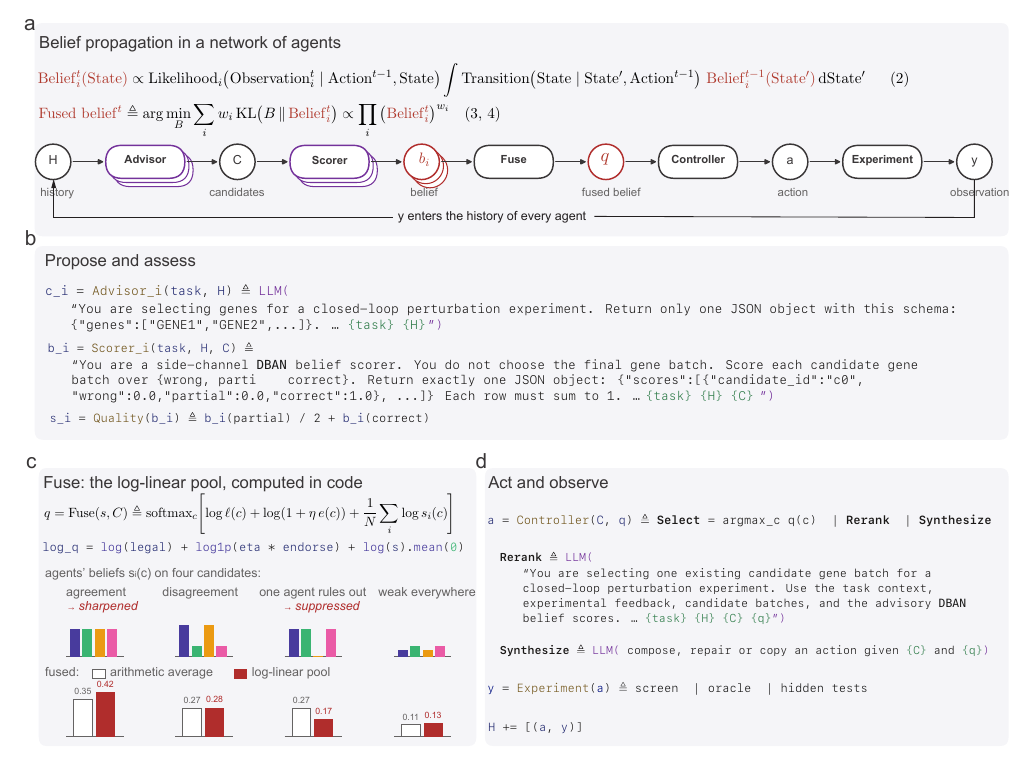}
\caption{\textbf{Principles of collective belief coordination in scientific discovery.}
\textbf{a},~Belief coordination connects distributed scientific reasoning with experimental feedback. Agents propose competing hypotheses, express individual beliefs and integrate experimental observations into subsequent decisions.
\textbf{b},~Individual belief formation, in which agents independently propose candidate scientific actions and evaluate competing hypotheses based on their available knowledge and experimental history.
\textbf{c},~Collective belief formation through variational information projection, integrating individual judgments into a shared belief distribution that guides hypothesis selection.
\textbf{d},~Belief-guided experimental selection and feedback, in which collective judgments inform the next scientific action and measured outcomes guide subsequent rounds of discovery.}
\label{fig:principle}
\end{figure*}

\section{Results}
\label{sec:results}

DBAN turns the partial judgements of several agents into one decision through a loop that any laboratory would recognize (\Cref{fig:main1}). Several advisor agents, here heterogeneous language models, each propose a candidate action for the current question: a batch of genes to knock out, a batch of molecules to test, an implementation of a function. Several scorer agents then read the whole pool of candidates and state, for each one, how likely it is to be wrong, partially right or right. These stated beliefs are fused in code, by a rule derived below, into one collective belief over the candidates. A controller acts on that belief, executing the most believed candidate or using the beliefs to choose or compose an action. The action is executed through the native interface of the scientific environment, and the measured outcome, and only that outcome, enters the history of every agent before the next round. \Cref{fig:main1}b shows these quantities in one recorded execution, in which the three hits of the first batch led three agents to propose V-ATPase subunits and the fused belief to favour the batch that yielded two further hits.

The loop differs from text-based coordination at one step only, between proposal and action (\Cref{fig:main1}c,d). MoA, debate and voting also propose, act and observe; what they pass between agents is text, and what decides is a model reading that text or a count of coincident answers. DBAN passes beliefs about complete candidate actions, so complementary hypotheses can be combined even when no two agents agree, a hypothesis proposed by a single agent is still assessed by all, and the network decides by an explicit computation that is logged and can be audited (\Cref{fig:main1}e). The advisors and scorers are off-the-shelf models, and the same four models serve both roles. We now give these operations the probabilistic reading that fixes the fusion rule; Methods gives the particle algorithm and \Cref{app:proof} the proofs.

\subsection{Belief representation}
\label{sec:formalism}

\paragraph{A network of agents as a Dec-POMDP.}
A scientific decision problem has a latent state $X_t$, for example which genes regulate a phenotype or which implementation of a function is correct, that is revealed only through the outcomes of executed experiments. $N$ agents take a joint action $A_t=(A^1_t,\dots,A^N_t)$ and receive observations $Y_t=(Y^1_t,\dots,Y^N_t)$. Following the standard Dec-POMDP\citep{bernstein2002complexity,oliehoek2016concise}, the state evolves through a transition model $P(X_t\mid X_{t-1},A_{t-1})$; observations follow $O(Y_t\mid A_{t-1},X_t)=\prod_{i=1}^N O^i(Y^i_t\mid A_{t-1},X_t)$, which depends on the previous joint action because the feedback at round $t$ is the measured outcome of the experiment executed at round $t-1$; and agent $i$ receives reward $R^i(X_t,A_t)$. The agents seek a joint policy $\pi$ that maximizes
\begin{equation}
\mathbb{E}_{\tau\sim P(\tau\mid\pi)}\Big[\sum_{t=1}^{T}\sum_{i=1}^{N}R^i(X_t,A_t)\Big].
\label{eq:objective}
\end{equation}
\Cref{fig:main1}a draws this process and \Cref{fig:principle}a follows one round through the network (one recorded execution is unrolled in Supplementary Fig.~\sref{fig:decpomdp}).

\paragraph{Belief propagation.}
Each agent maintains a belief $B^i_t(X_t)=P(X_t\mid H^i_t)$, where the local history $H^i_t$ contains its own observations, the joint actions and the messages received from the other agents. The belief obeys the prediction--update recursion of Bayesian filtering\citep{thrun2005probabilistic},
\begin{equation}
\begin{aligned}
B^i_t(X_t)\;\propto\;{}&O^i(Y^i_t\mid A_{t-1},X_t)\\
&\times\int P(X_t\mid X_{t-1},A_{t-1})\,B^i_{t-1}(X_{t-1})\,\dd X_{t-1}.
\end{aligned}
\label{eq:filter}
\end{equation}
Given the joint actions, $B^i_t$ summarizes the history for predicting the state and the agent's own observations (\Cref{prop:belief_sufficiency}), but it is not sufficient for decentralized control, because an agent's optimal policy also depends on what the other agents have observed\citep{oliehoek2016concise}. Exchanging beliefs closes this gap (\Cref{fig:principle}a).

\paragraph{Belief communication as information projection.}
An agent $j$ fuses the beliefs it receives by the variational information projection
\begin{equation}
\begin{aligned}
\hat B^j_t&=\arg\min_{B}\sum_{i=1}^N w^{i\to j}_t\,\mathrm{KL}\big(B\,\|\,B^i_t\big)\\
&=\arg\min_{B}\Big[\int B\log B\,\dd x-\int B\sum_{i} w^{i\to j}_t\log B^i_t\,\dd x\Big],
\end{aligned}
\label{eq:projection}
\end{equation}
with non-negative weights summing to one. The entropy term keeps the fused belief from collapsing prematurely, and the second term aligns it with a weighted consensus. The minimizer has the closed form (\Cref{prop:geometric_aggregation})
\begin{equation}
\hat B^j_t(x)\;\propto\;\prod_{i=1}^N\big(B^i_t(x)\big)^{w^{i\to j}_t},
\label{eq:geometric}
\end{equation}
the logarithmic opinion pool\citep{genest1986combining}. Unlike averaging, the pool is multiplicative: a candidate that any confident agent rules out is strongly suppressed, and agreement sharpens the fused belief (\Cref{fig:principle}c). When agents share a prior and observe conditionally independent evidence, the pool recovers the centralized Bayesian posterior up to a tempering of the likelihood (\Cref{cor:centralized}); when their evidence is not independent, it sharpens without adding information, a point to which the experiments return.

\paragraph{Language models as proposals and likelihoods.}
Exact filtering is intractable for the open-ended hypothesis spaces of science, so DBAN represents beliefs by particles, the candidate actions written by the agents (Methods). At each decision, $N$ heterogeneous advisor models each propose one action conditioned on the visible history, giving a candidate set $\mathcal{C}_t=\{c^1_t,\dots,c^K_t\}$ with $K\le N$ after deduplication; a candidate proposed by several advisors is kept once with an endorsement count $e(c)$. Each of $N$ scorer models then reads the whole pool and returns, for every candidate, a categorical belief over the states \emph{wrong}, \emph{partial} and \emph{correct}, summarized by its expected quality and recalibrated within the pool to a score $s_i(c)$ (\Cref{fig:principle}b; Methods). With $s_i$ as agent $i$'s unnormalized belief, \cref{eq:geometric} with uniform weights gives the fused posterior
\begin{equation}
q(c)\;\propto\;\ell(c)\,\big(1+\eta\,e(c)\big)\prod_{i=1}^N s_i(c)^{1/N},
\label{eq:fused}
\end{equation}
where $\ell(c)\in\{0,1\}$ marks candidates that are legal in the benchmark's protocol and $1+\eta e(c)$ is a weak prior for independently repeated proposals. The fusion is computed in code rather than inside a prompt, so every posterior is exact, logged and inspectable.

\paragraph{Acting on the fused belief.}
A controller acts on $q$ with three levels of freedom (\Cref{fig:principle}d). \emph{Select} executes the posterior mode without a further model call. \emph{Rerank} shows the beliefs to a controller model, which must choose one existing candidate. \emph{Synthesis} lets the controller compose, repair or copy an action given the candidates and their beliefs; MoA is the special case of Synthesis in which no beliefs are computed or shown. The chosen action is executed through the benchmark's native interface, and its measured outcome enters the history of every agent, which conditions both the proposals and the beliefs of the next round; DBAN never observes the outcomes of unexecuted candidates. Optionally, the propose--score--fuse cycle is repeated for several internal layers before acting.

\subsection{Belief coordination improves scientific decisions}
\label{sec:main_results}

We tested whether coordinating beliefs improves scientific decisions in three domains that differ in the action a network commits and the feedback it receives. In gene-perturbation design\citep{roohani2025biodiscoveryagent} the action is a batch of eight genes to knock out in a genome-wide CRISPR screen and the feedback is the measured phenotype of each; in molecular optimization\citep{gao2022pmo,huang2021tdc}, a batch of eight molecules scored by a property oracle; in scientific computing\citep{tian2024scicode}, an implementation of one substep of a research problem, judged by hidden tests. The network is a pool of four open-weight models of 4--9 billion parameters. DBAN is compared with each model alone and with five multi-agent methods built from the same four models (MoA, majority voting, self-consistency, multi-agent debate and RMoA\citep{xie2025rmoa}) at the same experimental budgets, each configuration executed three times on the complete evaluation set (\Cref{tab:pool_scores}; all metrics in Supplementary Table~\sref{tab:main_results_pools}). The molecular comparison uses the corrected closed-loop reruns (Methods).

Belief coordination gives the best or second-best decisions in every domain. DBAN has the highest mean score in gene-perturbation design (23.3\% of selections were hits, against 19.1\% for the best alternative, Qwen3.5-9B alone) and in molecular design (26.8 against 26.4 for Ministral~3-8B alone), and the second-highest in scientific computing (40.0\% of substeps passed, against 41.3\% for multi-agent debate). No other method ranks in the top two in all three domains: the average rank of DBAN is 1.3, against 4.3 for MoA, the next best method, and 2.3 (95\% interval 1.0--3.7) against 4.3 when the evaluation units are resampled (Supplementary Fig.~\sref{fig:pool_statistics}e). Per evaluation unit, its mean gain over every comparator is positive in the two experimental domains and over seven of the nine comparators in scientific computing (Supplementary Fig.~\sref{fig:pool_statistics}c,d). The paired tests reach significance against the weaker comparators; the differences to the strongest alternatives, including the 0.37-point molecular margin over Ministral, are within the resolution of 6, 20 and 15 units.
\begin{table*}[t]
\centering

\caption{\textbf{Collective scientific discovery across diverse domains and model scales.}
Comparison of individual language models and multi-agent coordination strategies across gene-perturbation design (BioDiscoveryAgent), molecular optimization (PMO/TDC) and scientific computing (SciCode).  Performance is measured by experimentally validated hits, molecular optimization quality and successful computational steps, respectively. Higher values indicate better performance, with the best and second-best results highlighted in bold and underlined, respectively.}

\label{tab:pool_scores}
\small
\renewcommand{\arraystretch}{1.12}
\begin{tabular}{@{}llccc>{\hspace{1.6em}}lccc@{}}
\toprule
 & \multicolumn{4}{c}{\textbf{Small open pool} (4--9 billion parameters)} & \multicolumn{4}{>{\hspace{1.6em}}c@{}}{\textbf{Large open pool} (27--119 billion parameters)} \\
\cmidrule(r){2-5} \cmidrule(l{1.6em}){6-9}
\textbf{Method} & \textbf{Model} & \textbf{BioDisc.} & \textbf{PMO/TDC} & \textbf{SciCode} & \textbf{Model} & \textbf{BioDisc.} & \textbf{PMO/TDC} & \textbf{SciCode} \\
 & & Hit$\uparrow$ & Top-10$\uparrow$ & Step$\uparrow$ & & Hit$\uparrow$ & Top-10$\uparrow$ & Step$\uparrow$ \\
\midrule
Single model & Qwen3.5-9B & \underline{19.1} & 11.3 & 38.0 & Qwen3.5-27B & 13.5 & 21.9 & 54.7 \\
 & Gemma 4-E4B & 10.4 & 12.9 & 27.3 & Gemma 4-31B & 11.1 & 25.7 & 54.0 \\
 & Ministral 3-8B & 16.3 & \underline{26.4} & 25.3 & Mistral Small 4 & \underline{18.1} & 26.5 & 41.3 \\
 & GLM-4.6V-Flash & 16.7 & 8.6 & 25.3 & GLM-4.6V-106B & 16.7 & 10.2 & 32.0 \\
\midrule
\multicolumn{2}{@{}l}{Mixture-of-Agents\citep{wang2025mixtureofagents}} & 18.4 & 23.1 & 32.0 & & 17.4 & \underline{30.7} & 54.7 \\
\multicolumn{2}{@{}l}{Majority vote} & 18.4 & 14.0 & 36.7 & & 13.9 & 21.0 & \underline{55.3} \\
\multicolumn{2}{@{}l}{Self-consistency\citep{wang2022self}} & 16.0 & 22.3 & 32.0 & & 9.4 & 27.5 & 46.7 \\
\multicolumn{2}{@{}l}{Multi-agent debate\citep{10.5555/3692070.3692537}} & 15.3 & 16.2 & \underline{41.3} & & 16.0 & 24.7 & 54.0 \\
\multicolumn{2}{@{}l}{RMoA\citep{xie2025rmoa}} & 8.3 & 21.5 & 38.7 & & 17.0 & 26.5 & 51.3 \\
\midrule
\multicolumn{2}{@{}l}{{\textbf{DBAN}}} & \textbf{23.3} & \textbf{26.8} & \textbf{43.0} & & \textbf{18.7} & \textbf{33.1} & \textbf{55.8} \\
\bottomrule
\end{tabular}
\end{table*}

The improvement holds against text aggregation of the same proposals, and not only against single models. MoA uses the same advisors and the same final model as DBAN and differs chiefly in that it neither computes nor shows beliefs; it scores below its own strongest member in every domain, and DBAN exceeds it by 4.9, 3.7 and 8.0 percentage points, although the corrected molecular difference is not significant. Methods that decide by agreement improve decisions only where answers can coincide: majority voting is competitive in scientific computing, where programs can be canonicalized and compared, but is the weakest multi-agent method in molecular design, where two agents rarely propose the same batch of eight molecules. Belief coordination does not need proposals to coincide, because every agent assesses every candidate. In scientific computing the systems also differ in protocol handling, such as candidate checks and a repair step, so that comparison is one of complete systems (Methods).

With larger models the improvement holds in two of the three domains. For a pool of four open-weight models of 27--119 billion parameters (Qwen3.5-27B, Gemma~4-31B, Mistral Small~4 and GLM-4.6V-106B; \Cref{tab:pool_scores}), DBAN again has the highest molecular score (33.1, against 30.7 for MoA and 26.5 for the best single model, Mistral Small~4), a column left unranked while the compatibility of RMoA's interface in that campaign is unresolved, and it ties majority voting for the highest substep accuracy in scientific computing (55.3\%, against 54.7\% for MoA and for Qwen3.5-27B alone). In gene-perturbation design its hit rate of 16.7\% is below that of Mistral Small~4 alone (18.1\%), of MoA (17.4\%) and of RMoA (17.0\%). These are descriptive means of three executions that share their seed settings; the paired statistics above were computed for the small pool only (Supplementary Note~\sref{app:model_pools}).

\begin{figure*}[tp]
\centering
\includegraphics[width=\linewidth]{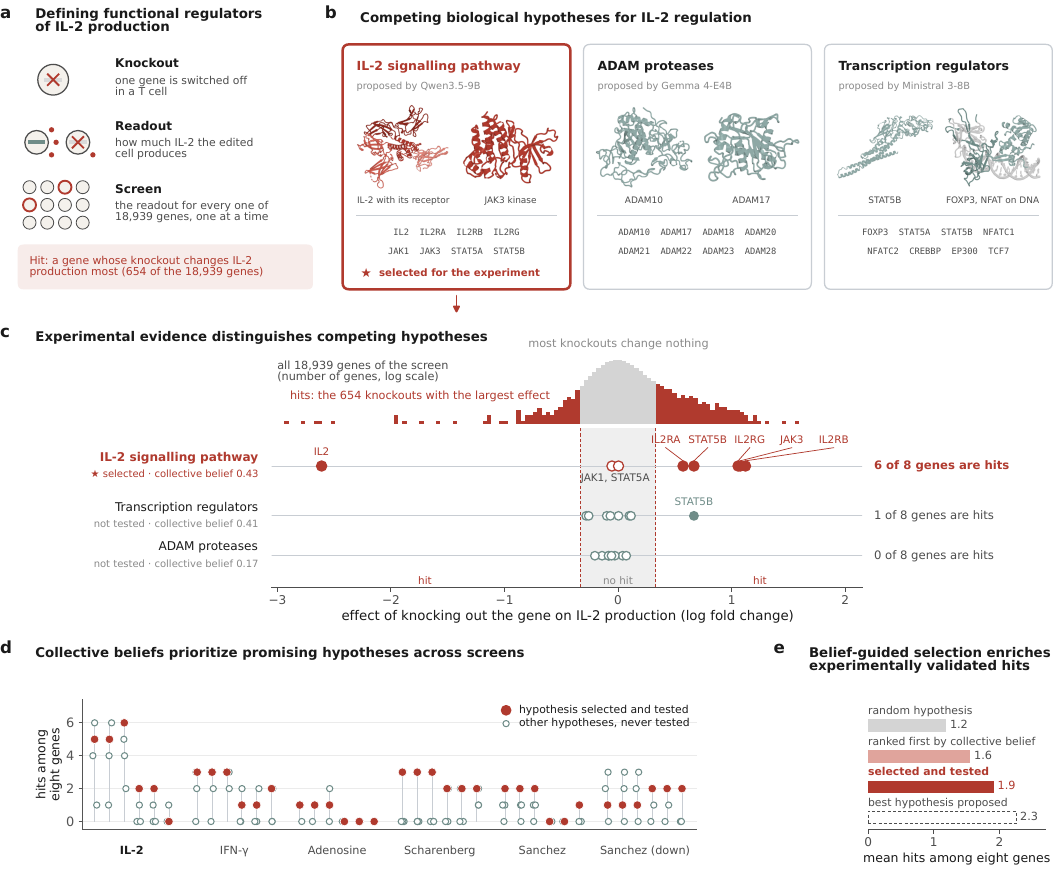}
\caption{\textbf{Collective beliefs guide scientific hypothesis selection.}
\textbf{a},~Defining functional regulators of IL-2 production. In a knockout screen, one gene is switched off in a T cell and the production of IL-2 is read out; repeating this for each of 18,939 genes gives every gene a measured effect, and the 654 genes with the largest effect are the hits. The network may test eight genes per round and does not see the measurements of genes it has not tested.
\textbf{b},~Competing biological hypotheses for IL-2 regulation. Three agents each propose eight genes to knock out; the cards show experimental structures of proteins encoded by each proposal (PDB 2B5I, 1YVJ, 6BE6, 1BKC, 6MBW and 3QRF) and its genes. The network selects the IL-2 signalling pathway (red) for the experiment. A fourth agent returned an incomplete proposal, which is not shown.
\textbf{c},~Experimental evidence distinguishes competing hypotheses. The histogram shows the measured effect of every knockout in the screen (log fold change of the IL-2 readout); knockouts outside the dashed lines are hits. Each row places the eight genes of one hypothesis on this scale (filled, hit; open, no hit), ordered by the collective belief that the network assigned to the hypothesis. Six of the eight selected genes are hits; the two other hypotheses were not tested, and their measurements are shown here only for comparison.
\textbf{d},~Collective beliefs prioritize promising hypotheses across screens. The same comparison is shown for all 36 recorded gene-perturbation decisions in six screens (three executions of two rounds each): the number of hits among the eight genes of the hypothesis that was selected and tested (red) and of the other hypotheses on the table (open). The selected hypothesis was the best one available in 27 of the 36 decisions.
\textbf{e},~Belief-guided selection enriches experimentally validated hits. Mean number of hits over these decisions for a randomly chosen hypothesis, the hypothesis ranked first by the collective belief, the hypothesis selected and tested, and the best hypothesis proposed.}
\label{fig:main3}
\end{figure*}

\subsection{Scientific discovery emerges from collective beliefs}
\label{sec:mechanisms}

In DBAN the experiment that is run is determined by the collective belief, so an outcome can be traced back to the judgements that selected it. To see where the decisions of belief coordination and of text aggregation part, we paired DBAN and MoA on every evaluation unit of one archived execution of each benchmark and, for each of the 29 units with different outcomes, assigned a single mechanism after auditing its prompts, candidates, beliefs, actions and feedback (Methods; Supplementary Fig.~\sref{fig:belief_audit}a). The audit is observational and describes those executions only; its molecular component predates the oracle correction and does not decompose the corrected molecular difference in \Cref{tab:pool_scores}.

In four of these decisions the collective belief recovered a hypothesis that text aggregation lost. In an IL-2 screen (\Cref{fig:main3}a--c; stated beliefs and the comparison with MoA in Supplementary Fig.~\sref{fig:demo_bio}), both methods received the same prompt and the same four candidate batches. Every scorer gave its highest belief to the IL-2-pathway batch, the fused posterior ranked it first by a narrow margin (0.43 against 0.41), and six of its eight genes were hits, knockouts among those with the largest measured effect in the screen, against one for the batch that MoA's aggregator chose; the controller returned no output in this decision, so the posterior mode was executed and the discovery came from the fused belief alone. In SciCode substep 44.1, a correct and an incorrect implementation were present in both pools; MoA copied the incorrect one, whereas in DBAN the two informative scorers placed the correct one first and the two scorers with uniform beliefs had no effect on the log-linear pool. For the drug-likeness objective, the controller used the beliefs to combine molecules from the two candidates it believed in, where MoA committed to one proposal. A collective belief can also mislead: the legacy molecular audit classified three decisions as misrankings, among them an isomer case with posterior 0.97 on a batch that the old oracle scored zero. That objective is affected by the correction, so these molecular labels need re-evaluation before they can explain the current aggregate difference.

The collective belief also orders hypotheses in agreement with outcomes that no agent has seen. We scored every legal candidate batch of all 36 gene-perturbation decisions of the repeated executions against the hidden hit set after the fact (\Cref{fig:main3}d,e). The batch ranked first by the fused belief would have yielded 1.6 hits on average, against 1.2 for a randomly chosen batch; the fused belief orders pairs of candidates with different hit counts correctly 64.6\% of the time, against 50\% for beliefs permuted within each decision ($P=0.0065$); and the batch acted on was the best available one in 27 of the 36 decisions. The fused posterior is normalized over each pool and is not a probability of experimental success, so this is alignment and not calibration. It shows that the hits found by the network follow from what the collective belief ranks highest, and are not found in spite of it.

\begin{figure*}[tp]
\centering
\includegraphics[width=\linewidth]{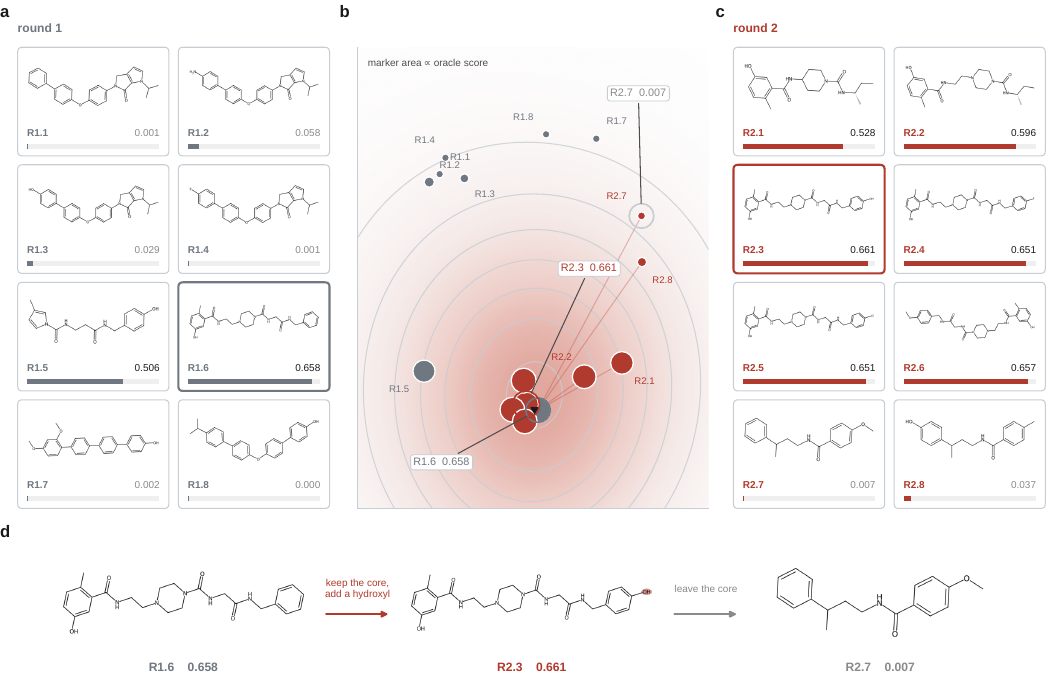}
\caption{\textbf{Experimental feedback guides iterative molecular discovery.}
An illustrative molecular optimization trajectory showing how experimental feedback informs subsequent hypothesis generation and refinement.
\textbf{a},~Initial molecular candidates and their evaluated properties, providing experimental feedback for subsequent exploration.
\textbf{b},~Evolution of the molecular search landscape across successive rounds, illustrating how new candidates explore chemical space in relation to previously evaluated molecules.
\textbf{c},~Feedback-informed molecular refinement, in which subsequent candidates increasingly explore the chemical neighbourhood of a promising initial molecule.
\textbf{d},~Structural comparison of selected molecular candidates, illustrating how targeted modifications can preserve promising molecular features while exploring alternative designs. }
\label{fig:main4}
\end{figure*}

\begin{figure*}[tp]
\centering
\includegraphics[width=\linewidth]{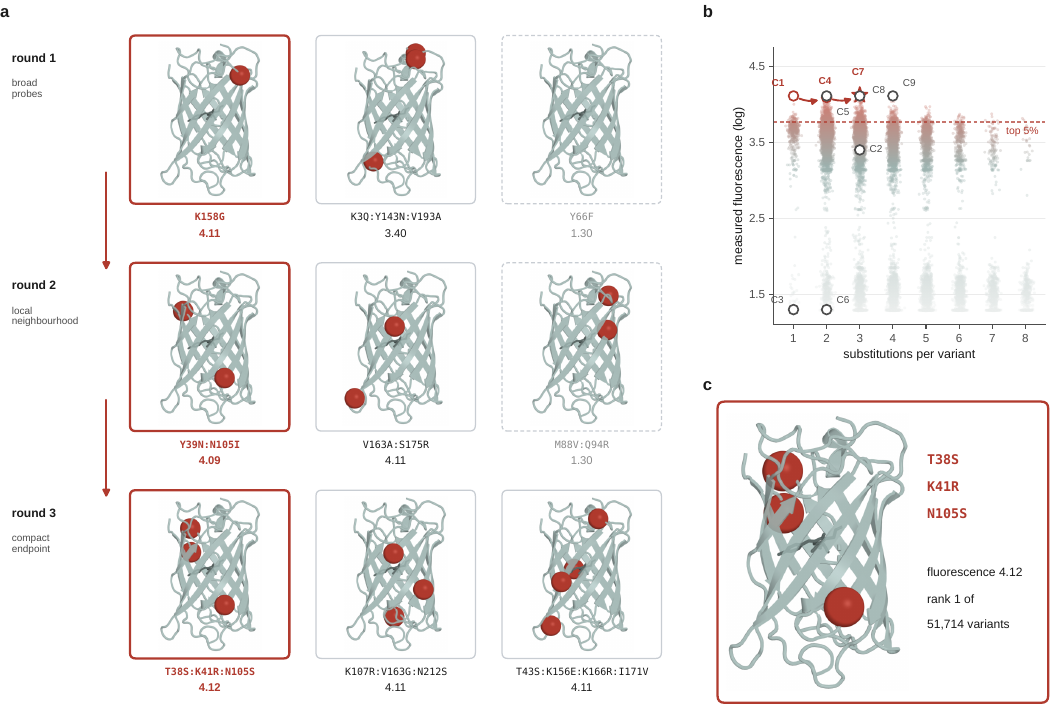}
\caption{\textbf{Experimental feedback guides iterative protein discovery.}
An illustrative trajectory of green fluorescent protein (GFP) variants showing how measured fluorescence can inform successive rounds of protein sequence exploration and refinement.
\textbf{a},~Successive generations of GFP variants mapped onto the protein structure, illustrating how experimental observations can guide the selection and refinement of promising substitutions. Highlighted variants indicate the explored lineage, while dashed frames indicate alternative candidates.
\textbf{b},~Exploration of the protein fitness landscape, showing how successive variants relate to the measured fluorescence distribution and how experimental feedback can guide the search toward promising regions of sequence space.
\textbf{c},~Structural representation of the selected GFP variant, illustrating how a combination of amino acid substitutions can retain and improve the measured protein property. This trajectory is illustrative, based on previously measured fluorescence data, and is not part of the evaluated DBAN benchmarks.}
\label{fig:main5}
\end{figure*}

\subsection{Belief propagation efficiently redirects collective search}
\label{sec:feedback}

Belief propagation carries each measurement into the next decision: the outcome of the executed action enters the history of every agent, and the proposals and beliefs of the following round are conditioned on it (\cref{eq:filter}). In the two experimental domains a unit allows two rounds of eight experiments, so any redirection must follow from a single round of feedback. The molecular trajectory and summaries below (\Cref{fig:main4}; Supplementary Fig.~\sref{fig:feedback_stats}) are analyses of the archived legacy-scorer runs, not measurements of the corrected molecular campaign in \Cref{tab:pool_scores}.

One round of feedback is enough to move the search to the neighbourhood of what was measured. \Cref{fig:main4} follows a molecular search on a fexofenadine objective: the first round probes distinct chemotypes, and the second round, proposed after their scores were observed, concentrates on the scaffold of the best first-round molecule and improves on it by adding a hydroxyl, while the one molecule that leaves the scaffold scores near zero. \Cref{fig:main5} shows the same redirection for protein variants: an illustrative GFP lineage moves from broad probes through a local neighbourhood to a triple substitution with the highest measured fluorescence of 51,714 variants.

The redirection passes through the beliefs. Supplementary Fig.~\sref{fig:feedback_cases} follows two further loops selected by a rule fixed before inspection (the largest gain from the first to the second round). In a knockout screen for genes whose loss lowers tau levels, the first round finds only MAPT, the tau gene itself; in the second round two advisors degenerate and a third returns no legal batch, but the fused belief favours the only new batch that builds on the feedback, for which a scorer explicitly cites the MAPT result, and that batch contains two new hits. In the amlodipine multi-property objective, the second-round belief strongly favours analogues of the first-round scaffold, which score no better than their parent, and the best molecule of the run comes from a low-belief candidate that the synthesis controller included: the belief supplied exploitation, and the controller's freedom supplied the exploration that paid off.

Across all units the search is redirected more often, and more closely, than with text aggregation. The second round improved the best molecule in 42 of 60 objective executions for DBAN against 30 for MoA (Supplementary Fig.~\sref{fig:feedback_stats}a), and unit by unit DBAN is ahead of MoA more often than behind in both experimental domains (Supplementary Fig.~\sref{fig:feedback_stats}b). Of DBAN's second-round molecules, 63\% are analogues of the first-round best, against 44\% for MoA, and 29\% improve on it, against 23\% (Supplementary Fig.~\sref{fig:feedback_stats}c). The redirection has a limit in this pool: in gene-perturbation design both methods found fewer hits in the second round than in the first, plausibly because the most evident candidates are proposed first (Supplementary Fig.~\sref{fig:feedback_cases}d).

\subsection{Phase analysis of distributed beliefs and expertise}
\label{sec:ablations}

We mapped the regimes in which belief coordination helps along two axes of the network: how many advisors contribute expertise, and how many times beliefs are exchanged before acting. These comparisons delimit regimes; they do not measure the conditional independence of the agents' evidence.

Along both axes, gene-perturbation decisions improve with the breadth of expertise and not with the depth of exchange (Supplementary Fig.~\sref{fig:belief_audit}b). Growing the advisor pool from one to four models, with all four scorers active, raises the hit rate monotonically from 10.8\% to 23.3\%, and three advisors already exceed four-advisor MoA; because the pool grows in a fixed order, this supports adding these particular models and not a model-independent effect of width. Repeating the propose--score--fuse cycle for up to four internal layers gives no consistent improvement: no depth improves on one layer by more than the spread between executions, four layers is the worst setting, and the calls grow fourfold. In matched cases a later layer can repair a decision or overwrite a good one.

The boundary these comparisons draw is therefore between evidence and exchange. Where the agents bring different expertise, as in the heterogeneous pool, distributing beliefs improves decisions and each added advisor contributes; repeating the exchange among the same agents does not. Complementary evidence is a possible explanation of that boundary, not a demonstrated cause: the conditional-independence assumption behind the posterior reading of \cref{eq:geometric} is not tested here, and comparisons of agent pools alone do not establish whether it holds (same-backbone and frontier-model conditions: Supplementary Note~\sref{app:protocols}).

\section{Discussion}
\label{sec:discussion}

We began from the observation that scientific knowledge is distributed while the choice of an experiment is collective, and asked how agents with incomplete and conflicting hypotheses can reach that choice without one model that reconciles everything. The answer that DBAN embodies is that each agent states a belief about every candidate action on the table, the beliefs are fused by a rule derived from an information projection, and the experiment tests and revises the result. Across three kinds of scientific action, a network of small models coordinated in this way was the only method to rank in the top two in every domain. Separately, archived decisions linked fused beliefs to the selected action, gene-perturbation beliefs ordered candidates in agreement with outcomes that no agent had seen, and historical trajectory analyses described refinement around measured feedback. Those mechanism observations do not identify the cause of the current corrected molecular score difference.

These observations motivate an explanation in terms of complementary evidence rather than establish it. Previous multi-agent systems coordinate language models through generated text or through agreement between final answers\citep{wang2025mixtureofagents,10.5555/3692070.3692537,wang2022self}; DBAN instead makes candidate beliefs explicit. Adding the tested advisors improved gene-perturbation scores, whereas repeated deliberation produced no consistent improvement. Conditional independence is an assumption of the posterior interpretation, not a property demonstrated by using different models or disproved solely by copying one backbone. Whether diversity across models, tools and data supplies more useful evidence than further exchange remains a hypothesis for controlled experiments (related work: Supplementary Note~\sref{app:related}).

Several limitations bound these conclusions. The evaluation covers three benchmarks, four small open-weight models and three executions of each configuration with a shared base seed, so small differences between methods are within the spread between executions. The comparisons are of complete systems at matched experimental budgets, not at matched inference cost, and in scientific computing they include protocol differences. Corrected molecular scores narrowly favour DBAN over the best small Single model, without a significant paired difference; the molecular mechanism, feedback and controller analyses still describe archived legacy-scorer runs. The same-backbone and frontier-model conditions reported in the Supplementary Information are incomplete for corrected PMO and differ in sampling control and in the wording of gene-perturbation feedback, so they isolate neither model scale nor prompt effects. The theory is realized only in part (uniform fusion weights, no information-seeking control, resampling by retention). The benchmarks themselves are young: agentic evaluations of scientific work are still being built and calibrated\citep{liu2026sciagentarena,wang2026firebench}, their tasks and verdicts need auditing\citep{wang2026benchmarkaudit,nie2026verification}, and agent failures need to be attributed before they can be repaired\citep{zhu2026agentdebugx}. Finally, all evaluations are retrospective or in silico; prospective experiments are the ultimate test and are beyond the scope of this paper.

The constraints that make scientific intelligence distributed, specialized expertise, limited computing resources at instruments, single points of failure and data that cannot leave a laboratory, are motivations here, not results. In the present implementation only the formation of beliefs is distributed: the agents share an experimental history, a candidate pool, a fusion step and a controller. We did not test edge deployment, exchange of beliefs without shared data, or robustness to a faulty or adversarial agent, and a multiplicative pool can be dominated by one confidently wrong belief. Because a stated belief is a compact message that does not expose the evidence behind it, these settings are natural next tests.

As AI systems for science move from single models to networks of agents that choose experiments, their coordination needs a representation that can be tested against data. DBAN provides one by making the partial beliefs of scientific agents explicit, composable and revisable, and by letting the experiment decide between them.

\section{Methods}
\label{sec:methods}

We first define the problem that each agent solves. At round $t$, agent $i$ holds a belief $B^i_{t-1}$ over the latent scientific state, the network has executed the joint action $A_{t-1}$, and the agent receives the local observation $Y^i_t$, the measured outcome of that action. Given the transition model $P(X_t\mid X_{t-1},A_{t-1})$ and the observation model $O^i(Y^i_t\mid A_{t-1},X_t)$ of the Dec-POMDP, the agent must compute the updated belief $B^i_t$ of \cref{eq:filter}, which it then communicates for fusion (\cref{eq:geometric}). The integral in \cref{eq:filter} has no closed form when $X_t$ ranges over an open-ended hypothesis space, so the problem is solved approximately: the belief is represented by $K$ weighted particles, $\mathcal{B}^i_t=\{(X^{(k)}_t,w^{(k)}_t)\}_{k=1}^K$ with $B^i_t(x)\approx\sum_{k=1}^K w^{(k)}_t\delta(x-X^{(k)}_t)$, and the update is a sequential Monte Carlo approximation of the filter\citep{doucet2001sequential} (\Cref{alg:particle}).

\Cref{alg:particle} takes the previous particle belief $\mathcal{B}^i_{t-1}$, the joint action, the local observation, the two models and a resampling threshold $\tau$, and returns $\mathcal{B}^i_t$ in four steps. In the prediction step, every hypothesis is propagated through the transition model, $X^{(k)}_t\sim P(X_t\mid X^{(k)}_{t-1},A_{t-1})$. In the observation update, each propagated hypothesis is assessed for its consistency with the feedback through the likelihood $\ell^{i,(k)}_t=O^i(Y^i_t\mid A_{t-1},X^{(k)}_t)$, which multiplies its previous weight. The weights are then normalized to sum to one; if every hypothesis is inconsistent with the observation and the total weight is zero, they are reset to the uniform value $1/K$. Finally, particle diversity is assessed by the effective sample size $\mathrm{ESS}_t=1/\sum_k(w^{(k)}_t)^2$: when it falls below $\tau K$ (conventionally $\tau=1/2$), $K$ hypotheses are redrawn with probabilities equal to their weights and the weights are reset to $1/K$, so that the belief does not degenerate onto a single particle. This importance-sampling recursion converges to the exact filter as $K\to\infty$ (\Cref{prop:particle_approximation}), and multinomial resampling preserves the consistency\citep{doucet2001sequential}.

DBAN realizes these steps with language models. The particles are the candidate actions on the table. Advisors play the role of the prediction step: each writes a candidate conditioned on the visible history, which contains the executed actions and their measured outcomes. Scorers play the role of the observation update: each assesses every candidate against the same history and returns the weight that it assigns to it. Normalization is carried out over the candidate pool when the beliefs are fused (\cref{eq:fused}). Resampling is replaced by retention: across internal layers the top-ranked candidates are kept and passed to the next layer as references, a deterministic surrogate, and the implementation does not compute an effective sample size.

\begin{algorithm}[t]
\footnotesize
\caption{Particle-based approximation of individual belief updates}
\label{alg:particle}
\begin{algorithmic}[1]
\Require Previous particle belief
$\mathcal{B}_{t-1}^{i}
=\{(X_{t-1}^{(k)},w_{t-1}^{(k)})\}_{k=1}^{K}$;
joint action $A_{t-1}$;
local observation $Y_t^i$;
transition model $P$;
observation model $O^i$;
resampling threshold $\tau$
\Ensure Updated particle belief
$\mathcal{B}_{t}^{i}
=\{(X_t^{(k)},w_t^{(k)})\}_{k=1}^{K}$

\Statex \Comment{Prediction: propagate hypotheses through the transition model}
\For{$k=1,\ldots,K$}
    \State $X_t^{(k)} \sim
    P(X_t \mid X_{t-1}^{(k)},A_{t-1})$
\EndFor

\Statex \Comment{Observation update: evaluate consistency with feedback}
\For{$k=1,\ldots,K$}
    \State $\ell_t^{i,(k)}
    \gets O^i(Y_t^i\mid A_{t-1},X_t^{(k)})$
    \State $\widetilde{w}_t^{(k)}
    \gets w_{t-1}^{(k)}\ell_t^{i,(k)}$
\EndFor

\Statex \Comment{Normalization: construct the updated belief}
\State $Z_t \gets \sum_{k=1}^{K}\widetilde{w}_t^{(k)}$
\If{$Z_t>0$}
    \For{$k=1,\ldots,K$}
        \State $w_t^{(k)}
        \gets \widetilde{w}_t^{(k)}/Z_t$
    \EndFor
\Else
    \For{$k=1,\ldots,K$}
        \State $w_t^{(k)}\gets 1/K$
    \EndFor
\EndIf

\Statex \Comment{Particle diversity: assess weight degeneracy}
\State $\mathrm{ESS}_t
\gets \left(\sum_{k=1}^{K}(w_t^{(k)})^2\right)^{-1}$

\If{$\mathrm{ESS}_t < \tau K$}
    \State Sample ancestor indices
    $J_1,\ldots,J_K$
    with $\Pr(J_k=j)=w_t^{(j)}$
    \For{$k=1,\ldots,K$}
        \State $\widehat{X}_t^{(k)}
        \gets X_t^{(J_k)}$
    \EndFor
    \For{$k=1,\ldots,K$}
        \State $X_t^{(k)}
        \gets \widehat{X}_t^{(k)}$
        \State $w_t^{(k)}\gets 1/K$
    \EndFor
\EndIf

\Statex \Comment{Belief representation}
\State $b_t^i(x)
\approx \sum_{k=1}^{K}
w_t^{(k)}\delta(x-X_t^{(k)})$
\State \Return $\mathcal{B}_t^i$
\end{algorithmic}
\end{algorithm}

The weight that a scorer assigns is elicited as follows. Each scorer receives the task, the visible history and the complete candidate pool, and returns for every candidate a categorical belief $b_i(c)=(b^{\mathrm{w}}_i,b^{\mathrm{p}}_i,b^{\mathrm{c}}_i)$ over the states wrong, partial and correct, summarized by its expected quality $\bar s_i(c)=b^{\mathrm{p}}_i(c)/2+b^{\mathrm{c}}_i(c)$. Because language models use the probability scale inconsistently, the scores of one scorer can be recalibrated within the current pool before fusion: the max--min variant maps them affinely to $[\tfrac12-\alpha,\tfrac12+\alpha]$, and the centred variant rescales the deviation from the scorer's pool mean to amplitude $\alpha$. Recalibration preserves each scorer's ranking while preventing a single over-confident scorer from dominating the product. The fusion of \cref{eq:fused} uses uniform weights $w_i=1/N$ and $\eta=0.05$. The Rerank and Synthesis controllers use Qwen3.5-9B. Information-seeking control, which would choose actions by expected information gain (\Cref{prop:info_gain}), is not implemented as a separate objective; exploration enters only through the scorer instructions, which ask to reward coverage of distinct mechanisms when little feedback is available.

\subsection{Benchmarks}
The benchmark protocols below define the three tasks; Supplementary Note~\sref{app:protocols} gives the complete protocols. All methods use the same evaluation items and the same experimental budgets, and invalid actions and failed substeps remain in the budget or denominator.

\emph{BioDiscoveryAgent.} We use the retrospective screen data\citep{roohani2025biodiscoveryagent} through a single-gene perturbation interface on six datasets (IFNG, IL2, Carnevale22\_Adenosine, Scharenberg22, Sanchez21\_down and Sanchez21); two datasets whose schemas require gene-pair actions or do not match the single-gene adapter are excluded for every method. Measurements and hit labels of unqueried genes are never exposed. The protocol evaluates decisions against existing measurements; it is not a prospective biological validation.

\emph{PMO/TDC.} We use the Therapeutics Data Commons oracles\citep{huang2021tdc} for 20 objectives of the practical molecular optimization benchmark\citep{gao2022pmo}; three objectives whose pretrained classifiers were unavailable are excluded. With $s_{o,(k)}$ the $k$th highest of the 16 scores of objective $o$, including zeros for invalid, duplicate or missing molecules, the score is $\frac{1}{20}\sum_{o}\frac{1}{10}\sum_{k=1}^{10}s_{o,(k)}$. This is a 16-call adaptation, not the original evaluation with 10,000 oracle calls. A post-run audit identified defects affecting four objectives. The 8B-pool comparison now uses corrected closed-loop reruns of those objectives and independently certified unchanged results for the other sixteen; RMoA reruns all twenty. Other open-model corrections are pending. GPT results remain explicitly labelled legacy-scorer references and are not directly comparable with corrected molecular scores. The Supplementary Information specifies the correction and retained evidence.

\emph{SciCode.} We evaluate the 15 problems and 50 substeps of the validation split\citep{tian2024scicode} without the optional background explanations. Substeps are solved sequentially, each conditioned on the agent's own earlier code, so errors can propagate. A substep passes only if its hidden tests complete within 300\,s.

\subsection{Models and comparison methods}
The heterogeneous pool comprises Qwen3.5-9B, Gemma~4-E4B-it, Ministral~3-8B-Instruct-2512 and GLM-4.6V-Flash, served through local inference endpoints. Conditions in which all four agent slots of every method run on one backbone, and the frontier-model conditions accessed through an API, are reported in Supplementary Note~\sref{app:protocols}. DBAN uses the four models as advisors and scorers. MoA\citep{wang2025mixtureofagents} uses the same four advisors and a Qwen3.5-9B aggregator. Majority voting takes one proposal from each model, and self-consistency\citep{wang2022self} takes four Qwen3.5-9B samples; both select the plurality of canonicalized answers. Multi-agent debate\citep{10.5555/3692070.3692537} uses four agents and two rounds. RMoA\citep{xie2025rmoa} uses four experts, up to four layers, embedding-based diversity selection retaining two responses, and residual-based termination. In SciCode, MoA and DBAN receive deterministic annotations of candidate code, several baselines apply candidate acceptance checks, and the DBAN pipeline adds a consistency review and a conditional repair step (Supplementary Note~\sref{app:protocols}); the SciCode comparison is therefore one of complete systems.

\subsection{DBAN configurations}
All primary DBAN runs use one internal layer and fix the controller and recalibration per benchmark before the repeated executions. In BioDiscoveryAgent, scorer beliefs are max--min recalibrated with $\alpha=0.25$, candidates are shown to scorers in a blinded and balanced order, and the controller is Rerank. In PMO/TDC, recalibration is disabled and the controller is Synthesis. In SciCode, beliefs are centred with $\alpha=0.25$ and displayed to the controller at temperature 4; the pool additionally contains a scored Qwen3.5-9B candidate and an unscored MoA-style aggregate, and the Synthesis controller is followed by the review and repair steps. The other controllers are evaluated as separate configurations and were not substituted into the primary comparison after observing scores.

\section{Data availability}
The BioDiscoveryAgent screens, the TDC oracles and the SciCode problems are publicly available from their original releases\citep{roohani2025biodiscoveryagent,huang2021tdc,tian2024scicode}. Per-execution scores, configurations and audit records are provided in Supplementary Note~\sref{sec:experimental-results}; execution traces are available from the corresponding authors.

\section{Code availability}
The DBAN implementation, benchmark adapters and figure scripts are available at \url{https://github.com/AI4SciDisc/dban}.

\section{Acknowledgements}
JL would like to acknowledge the funding support from Shell Inc.

\section{Competing interests}
The authors declare no competing interests.

\bibliographystyle{naturemag}
{\footnotesize\bibliography{references}}

@article{astrom1965optimal,
  title        = {Optimal Control of Markov Processes with Incomplete State Information},
  author       = {{\AA}str{\"o}m, Karl Johan},
  journal      = {Journal of Mathematical Analysis and Applications},
  volume       = {10},
  pages        = {174--205},
  year         = {1965},
  doi          = {10.1016/0022-247X(65)90154-X}
}

@article{kaelbling1998planning,
  title        = {Planning and Acting in Partially Observable Stochastic Domains},
  author       = {Kaelbling, Leslie Pack and Littman, Michael L. and Cassandra, Anthony R.},
  journal      = {Artificial Intelligence},
  volume       = {101},
  number       = {1--2},
  pages        = {99--134},
  year         = {1998},
  doi          = {10.1016/S0004-3702(98)00023-X}
}

@book{doucet2001sequential,
  title        = {Sequential Monte Carlo Methods in Practice},
  editor       = {Doucet, Arnaud and de Freitas, Nando and Gordon, Neil J.},
  publisher    = {Springer},
  year         = {2001},
  doi          = {10.1007/978-1-4757-3437-9}
}

@book{thrun2005probabilistic,
  title        = {Probabilistic Robotics},
  author       = {Thrun, Sebastian and Burgard, Wolfram and Fox, Dieter},
  publisher    = {The MIT Press},
  year         = {2005},
  isbn         = {9780262201629}
}

@article{bernstein2002complexity,
  title        = {The Complexity of Decentralized Control of Markov Decision Processes},
  author       = {Bernstein, Daniel S. and Givan, Robert and Immerman, Neil and Zilberstein, Shlomo},
  journal      = {Mathematics of Operations Research},
  volume       = {27},
  number       = {4},
  pages        = {819--840},
  year         = {2002},
  doi          = {10.1287/moor.27.4.819.297}
}

@book{oliehoek2016concise,
  title        = {A Concise Introduction to Decentralized {POMDP}s},
  author       = {Oliehoek, Frans A. and Amato, Christopher},
  series       = {SpringerBriefs in Intelligent Systems},
  publisher    = {Springer},
  year         = {2016},
  doi          = {10.1007/978-3-319-28929-8},
  isbn         = {978-3-319-28927-4}
}

@inproceedings{
wang2022self,
title={Self-Consistency Improves Chain of Thought Reasoning in Language Models},
author={Xuezhi Wang and Jason Wei and Dale Schuurmans and Quoc V Le and Ed H. Chi and Sharan Narang and Aakanksha Chowdhery and Denny Zhou},
booktitle={The Eleventh International Conference on Learning Representations },
year={2023},
url={https://openreview.net/forum?id=1PL1NIMMrw}
}

@inproceedings{taubenfeld-etal-2025-confidence,
    title = "Confidence Improves Self-Consistency in {LLM}s",
    author = "Taubenfeld, Amir  and
      Sheffer, Tom  and
      Ofek, Eran  and
      Feder, Amir  and
      Goldstein, Ariel  and
      Gekhman, Zorik  and
      Yona, Gal",
    editor = "Che, Wanxiang  and
      Nabende, Joyce  and
      Shutova, Ekaterina  and
      Pilehvar, Mohammad Taher",
    booktitle = "Findings of the Association for Computational Linguistics: ACL 2025",
    month = jul,
    year = "2025",
    address = "Vienna, Austria",
    publisher = "Association for Computational Linguistics",
    url = "https://aclanthology.org/2025.findings-acl.1030/",
    doi = "10.18653/v1/2025.findings-acl.1030",
    pages = "20090--20111",
    ISBN = "979-8-89176-256-5",
}

@inproceedings{10.5555/3692070.3692537,
author = {Du, Yilun and Li, Shuang and Torralba, Antonio and Tenenbaum, Joshua B. and Mordatch, Igor},
title = {Improving factuality and reasoning in language models through multiagent debate},
year = {2024},
publisher = {JMLR.org},
booktitle = {Proceedings of the 41st International Conference on Machine Learning},
articleno = {467},
numpages = {31},
location = {Vienna, Austria},
series = {ICML'24}
}

@inproceedings{liang-etal-2024-encouraging,
    title = "Encouraging Divergent Thinking in Large Language Models through Multi-Agent Debate",
    author = "Liang, Tian  and
      He, Zhiwei  and
      Jiao, Wenxiang  and
      Wang, Xing  and
      Wang, Yan  and
      Wang, Rui  and
      Yang, Yujiu  and
      Shi, Shuming  and
      Tu, Zhaopeng",
    editor = "Al-Onaizan, Yaser  and
      Bansal, Mohit  and
      Chen, Yun-Nung",
    booktitle = "Proceedings of the 2024 Conference on Empirical Methods in Natural Language Processing",
    month = nov,
    year = "2024",
    address = "Miami, Florida, USA",
    publisher = "Association for Computational Linguistics",
    url = "https://aclanthology.org/2024.emnlp-main.992/",
    doi = "10.18653/v1/2024.emnlp-main.992",
    pages = "17889--17904"
}

@inproceedings{
wang2025mixtureofagents,
title={Mixture-of-Agents Enhances Large Language Model Capabilities},
author={Junlin Wang and Jue WANG and Ben Athiwaratkun and Ce Zhang and James Zou},
booktitle={The Thirteenth International Conference on Learning Representations},
year={2025},
url={https://openreview.net/forum?id=h0ZfDIrj7T}
}

@inproceedings{roohani2025biodiscoveryagent,
  title     = {{BioDiscoveryAgent}: An {AI} Agent for Designing Genetic Perturbation Experiments},
  author    = {Roohani, Yusuf and Lee, Andrew and Huang, Qian and Vora, Jian and
               Steinhart, Zachary and Huang, Kexin and Marson, Alexander and
               Liang, Percy and Leskovec, Jure},
  booktitle = {The Thirteenth International Conference on Learning Representations},
  year      = {2025},
  url       = {https://openreview.net/forum?id=HAwZGLcye3}
}

@article{gao2022pmo,
  title   = {Sample Efficiency Matters: A Benchmark for Practical Molecular Optimization},
  author  = {Gao, Wenhao and Fu, Tianfan and Sun, Jimeng and Coley, Connor W.},
  journal = {arXiv preprint arXiv:2206.12411},
  year    = {2022},
  url     = {https://arxiv.org/abs/2206.12411}
}

@article{huang2021tdc,
  title   = {Therapeutics Data Commons: Machine Learning Datasets and Tasks for
             Drug Discovery and Development},
  author  = {Huang, Kexin and Fu, Tianfan and Gao, Wenhao and Zhao, Yue and
             Roohani, Yusuf and Leskovec, Jure and Coley, Connor W. and
             Xiao, Cao and Sun, Jimeng and Zitnik, Marinka},
  journal = {arXiv preprint arXiv:2102.09548},
  year    = {2021},
  url     = {https://arxiv.org/abs/2102.09548}
}

@article{tian2024scicode,
  title   = {{SciCode}: A Research Coding Benchmark Curated by Scientists},
  author  = {Tian, Minyang and Gao, Luyu and Zhang, Shizhuo Dylan and Chen, Xinan and
             Fan, Cunwei and Guo, Xuefei and Haas, Roland and Ji, Pan and
             Krongchon, Kittithat and Li, Yao and Liu, Shengyan and Luo, Di and
             Ma, Yutao and Tong, Hao and Trinh, Kha and Tian, Chenyu and
             Wang, Zihan and Wu, Bohao and Xiong, Yanyu and Yin, Shengzhu and
             Zhu, Minhui and Lieret, Kilian and Lu, Yanxin and Liu, Genglin and
             Du, Yufeng and Tao, Tianhua and Press, Ofir and Callan, Jamie and
             Huerta, Eliu and Peng, Hao},
  journal = {arXiv preprint arXiv:2407.13168},
  year    = {2024},
  url     = {https://arxiv.org/abs/2407.13168}
}

@article{genest1986combining,
  title={Combining probability distributions: A critique and an annotated bibliography},
  author={Genest, Christian and Zidek, James V.},
  journal={Statistical Science},
  volume={1},
  number={1},
  pages={114--135},
  year={1986}
}

@inproceedings{xie2025rmoa,
  title={{RMoA}: Optimizing Mixture-of-Agents through Diversity Maximization and Residual Compensation},
  author={Xie, Zhentao and others},
  booktitle={Findings of the Association for Computational Linguistics: ACL 2025},
  year={2025}
}

@article{boiko2023autonomous,
  title={Autonomous chemical research with large language models},
  author={Boiko, Daniil A. and MacKnight, Robert and Kline, Ben and Gomes, Gabe},
  journal={Nature},
  volume={624},
  pages={570--578},
  year={2023}
}

@article{bran2024chemcrow,
  title={Augmenting large language models with chemistry tools},
  author={M. Bran, Andres and Cox, Sam and Schilter, Oliver and Baldassari, Carlo and White, Andrew D. and Schwaller, Philippe},
  journal={Nature Machine Intelligence},
  volume={6},
  pages={525--535},
  year={2024}
}

@article{swanson2025virtual,
  title={The {Virtual Lab} of {AI} agents designs new {SARS-CoV-2} nanobodies},
  author={Swanson, Kyle and Wu, Wesley and Bulaong, Nash L. and Pak, John E. and Zou, James},
  journal={Nature},
  volume={646},
  pages={716--723},
  year={2025}
}

@article{ghareeb2025robin,
  title={Robin: A multi-agent system for automating scientific discovery},
  author={Ghareeb, Ali Essam and Chang, Benjamin and Mitchener, Ludovico and Yiu, Angela and Szostkiewicz, Caralyn J. and Laurent, Jon M. and Razzak, Muhammed T. and White, Andrew D. and Hinks, Michaela M. and Rodriques, Samuel G.},
  journal={arXiv preprint arXiv:2505.13400},
  year={2025}
}

@inproceedings{mcmahan2017communication,
  title={Communication-efficient learning of deep networks from decentralized data},
  author={McMahan, Brendan and Moore, Eider and Ramage, Daniel and Hampson, Seth and Ag{\"u}era y Arcas, Blaise},
  booktitle={Proceedings of the 20th International Conference on Artificial Intelligence and Statistics},
  series={Proceedings of Machine Learning Research},
  volume={54},
  pages={1273--1282},
  year={2017}
}

@article{yao2025roundtable,
  title={Roundtable Policy: Confidence-Weighted-Consensus Aggregation Improves Multi-Agent-System Reasoning},
  author={Yao, Yu and Dong, Jiayi and Qi, Zhenting and Wu, Tianyu and Zhang, Chengxi and Lakkaraju, Himabindu and Yang, Yang and Ji, Shuiwang and Du, Yilun and Li, Ju},
  journal={arXiv preprint arXiv:2509.16839},
  year={2025}
}

@article{yao2026streamofbelief,
  title={Stream of Belief: Eliciting Collective Intelligence through Latent Belief Dynamics},
  author={Yao, Yu and Dong, Jiayi and Du, Yilun},
  journal={arXiv preprint arXiv:2611.21250},
  year={2026}
}

@article{yao2026verifiedlab,
  title={VerifiedLab: Harnessing Knowns for Unknowns},
  author={Yao, Yu and Dong, Jiayi and Yang, Yang and Ji, Shuiwang and Li, Ju},
  journal={arXiv preprint arXiv:2610.37923},
  year={2026}
}

@inproceedings{dong2026perovskitenet,
  title={PerovskiteNet: A text-mined database of perovskite solar cells with fabrication details using large language models and data-driven performance prediction},
  author={Dong, Jiayi and Yao, Yu and Huang, Zijian and Yang, Yang},
  booktitle={The Second Workshop on Language Models for Scientific Discovery},
  year={2026},
  url={https://openreview.net/forum?id=Uxmlt1cuN8}
}

@inproceedings{yao2026morphbench,
  title={Morph-Bench: Can Vision--Language Models Ground Images in Physical Scales?},
  author={Yao, Yu and Hang, Yiqing and Zhang, Chengxi and Qi, Zhenting and Dong, Jiayi and Hsu, Chia-Wei and Luo, Hanjun and Liao, Ruixiang and Lakkaraju, Himabindu and Du, Yilun and Li, Ju},
  booktitle={2nd Workshop on Multimodal Reasoning and Slow Thinking in the Large Model Era: Towards System 2 and Beyond},
  year={2026},
  url={https://openreview.net/forum?id=N3GcmyaOoX}
}

@inproceedings{dong2026mavalm,
  title={MavaLM: In Search of a Verifiable Automated Database Harness for {AI} Scientists},
  author={Dong, Jiayi and Yao, Yu and Yang, Yang},
  booktitle={NeurIPS 2026 AI for Science Workshop: Verification in the Age of AI Scientists},
  year={2026},
  url={https://openreview.net/forum?id=cWY8sciruc}
}

@article{queen2026discoveryagent,
  title={DiscoveryAgent: A Framework for Scientist-centric Agentic AI},
  author={Queen, Owen and Ciuca, Ioana and Dann, Emma and Somalwar, Jean and You, Carine and others},
  journal={arXiv preprint arXiv:2611.21950},
  year={2026}
}

@article{liu2026labagent,
  title={LabAgent: Customize Any Research Hubs for Scientific Discoveries Using AI Agents},
  author={Liu, Lei and Zhang, Yikun and Chen, Jialin and Zhao, Wanjia and Ying, Rex and others},
  journal={arXiv preprint arXiv:2609.13437},
  year={2026}
}

@article{ma2026harnesstt,
  title={HarnessTTT: Learn to Optimize Harness at Test-Time for Scientific Discovery},
  author={Ma, Yingzi and Cao, Yulong and Li, Nanxi and Wu, Fang and Zhang, Yizhe and others},
  journal={arXiv preprint arXiv:2610.17370},
  year={2026}
}

@article{kleidermacher2026quantum,
  title={Discovering Models for Experimental Quantum Systems with Agentic AI},
  author={Kleidermacher, Hannah C. and Windt, Bennet and Bello, Miguel and Zou, James and Vu{\v{c}}kovi{\'c}, Jelena},
  journal={arXiv preprint arXiv:2611.00620},
  year={2026}
}

@article{mostafa2026orchestration,
  title={A local orchestration harness for molecular design with foundation models},
  author={Mostafa, Sakib and Ahamed, Md Atik and Zou, James and Xing, Lei and Islam, Md Tauhidul},
  journal={arXiv preprint arXiv:2611.03676},
  year={2026}
}

@article{liu2026hypoevolve,
  title={HypoEvolve: Genetic Algorithms Enable Multi-Agent LLMs to Discover Scientific Hypotheses},
  author={Liu, Jieyuan and Hu, Mengzhou and Chen, Jefferson and Kong, JungHo and Jagannatha, Pratibha and others},
  journal={arXiv preprint arXiv:2609.15938},
  year={2026}
}

@article{xu2026blindvariation,
  title={Blind Variation, Selective Retention: Improving Creative Idea Generation in AI Scientists},
  author={Xu, Guowei and Zou, Jiaru and Erdogan, Mete and Ye, Haotian and Lu, Pan and Zou, James},
  journal={arXiv preprint arXiv:2611.12184},
  year={2026}
}

@article{wang2026cellmaster,
  title={CellMaster: Collaborative Cell Type Annotation in Single-Cell Analysis},
  author={Wang, Zhen and Gao, Yiming and Liu, Jieyuan and Ma, Enze and Chen, Jefferson and others},
  journal={arXiv preprint arXiv:2602.13346},
  year={2026}
}

@article{miao2026fisher,
  title={Fisher-R1: Training LLM Agents for Reliable Hypothesis Testing},
  author={Miao, Jiacheng and Mu, Jin and Chen, Guanhua and Zou, James},
  journal={arXiv preprint arXiv:2608.07437},
  year={2026}
}

@article{gupta2026cognitiveload,
  title={Extraneous Cognitive Load in Large Language Models},
  author={Gupta, Arushi and Liu, Sheng and Zou, James},
  journal={arXiv preprint arXiv:2611.33197},
  year={2026}
}

@article{lei2026inertia,
  title={Thinking Inertia: {LLM}s Keep Thinking When Told Not To},
  author={Lei, Dianqiao and Lin, Kevin Qinghong and Lu, Pan and Torr, Philip and Zou, James},
  journal={arXiv preprint arXiv:2610.11765},
  year={2026}
}

@article{wei2013bounded,
  title={Consistent Bounded-Asynchronous Parameter Servers for Distributed {ML}},
  author={Wei, Jinliang and Dai, Wei and Kumar, Abhimanu and Zheng, Xun and Ho, Qirong and Xing, Eric P.},
  journal={arXiv preprint arXiv:1312.7869},
  year={2013}
}

@article{dai2014parameterserver,
  title={High-Performance Distributed {ML} at Scale through Parameter Server Consistency Models},
  author={Dai, Wei and Kumar, Abhimanu and Wei, Jinliang and Ho, Qirong and Gibson, Garth and Xing, Eric P.},
  journal={arXiv preprint arXiv:1410.8043},
  year={2014}
}

@article{lee2013strads,
  title={Structure-Aware Dynamic Scheduler for Parallel Machine Learning},
  author={Lee, Seunghak and Kim, Jin Kyu and Ho, Qirong and Gibson, Garth A. and Xing, Eric P.},
  journal={arXiv preprint arXiv:1312.5766},
  year={2013}
}

@article{lee2014primitives,
  title={Primitives for Dynamic Big Model Parallelism},
  author={Lee, Seunghak and Kim, Jin Kyu and Zheng, Xun and Ho, Qirong and Gibson, Garth A. and Xing, Eric P.},
  journal={arXiv preprint arXiv:1406.4580},
  year={2014}
}

@article{li2023distflashattn,
  title={{DISTFLASHATTN}: Distributed Memory-efficient Attention for Long-context {LLM}s Training},
  author={Li, Dacheng and Shao, Rulin and Xie, Anze and Xing, Eric P. and Ma, Xuezhe and others},
  journal={arXiv preprint arXiv:2310.03294},
  year={2023}
}

@inproceedings{li2023fednar,
  title={FedNAR: Federated Optimization with Normalized Annealing Regularization},
  author={Li, Junbo and Li, Ang and Tian, Chong and Ho, Qirong and Xing, Eric P. and others},
  booktitle={Advances in Neural Information Processing Systems},
  year={2023}
}

@article{chen2026pricereversal,
  title={The Price Reversal Phenomenon: When Cheaper Reasoning Models Cost More},
  author={Chen, Lingjiao and Zhang, Chi and He, Yeye and Stoica, Ion and Zaharia, Matei and Zou, James},
  journal={arXiv preprint arXiv:2603.23971},
  year={2026}
}

@article{liu2023llm360,
  title={{LLM}360: Towards Fully Transparent Open-Source {LLM}s},
  author={Liu, Zhengzhong and Qiao, Aurick and Neiswanger, Willie and Wang, Hongyi and Tan, Bowen and others},
  journal={arXiv preprint arXiv:2312.06550},
  year={2023}
}

@article{liu2026k2horizon,
  title={K2-Horizon: A Frontier Fleet of Open Source Language Models},
  author={Liu, Zhengzhong and Li, Haonan and Ma, Xuezhe and Moreno, Alexander and others},
  journal={arXiv preprint arXiv:2611.21003},
  year={2026}
}

@article{yun2026graphofagents,
  title={Graph-of-Agents: A Graph-based Framework for Multi-Agent {LLM} Collaboration},
  author={Yun, Sukwon and Peng, Jie and Li, Pingzhi and Fan, Wendong and Chen, Jie and others},
  journal={arXiv preprint arXiv:2604.17148},
  year={2026}
}

@article{zou2026recursive,
  title={Recursive Multi-Agent Systems},
  author={Zou, Jiaru and Pan, Rui and Qiu, Ruizhong and Lu, Pan and Diao, Shizhe and others},
  journal={arXiv preprint arXiv:2604.25917},
  year={2026}
}

@article{pappu2026selforganizing,
  title={Self-Organizing Agent Teams Learn to Reason Together},
  author={Pappu, Aneesh and Suzgun, Mirac and Kwon, Yongchan and Bianchi, Federico and El, Batu and others},
  journal={arXiv preprint arXiv:2609.22682},
  year={2026}
}

@article{bianchi2026collective,
  title={Harnessing the Collective Intelligence of {AI} Agents in the Wild for New Discoveries},
  author={Bianchi, Federico and Kwon, Yongchan and Pappu, Aneesh and Zou, James},
  journal={arXiv preprint arXiv:2606.10402},
  year={2026}
}

@article{liu2026cerebra,
  title={Cerebra: A Multidisciplinary {AI} Board for Multimodal Dementia Characterization and Risk Assessment},
  author={Liu, Sheng and Chen, Long and Zhao, Zeyun and Gou, Qinglin and Wei, Qingyue and others},
  journal={arXiv preprint arXiv:2603.21597},
  year={2026}
}

@article{el2026physics,
  title={Physics of Agents: Statistical Mechanics Predicts Collective Behavior of {AI} Agents},
  author={El, Batu and Paeng, Jinhee and Dinc, Fatih and Su, Shiye and Erdogan, Mete and others},
  journal={arXiv preprint arXiv:2608.16578},
  year={2026}
}

@article{wu2026teammates,
  title={Measuring {AI} Agents as Teammates with Collaborative Intelligence},
  author={Wu, Sean and Pappu, Aneesh and Zou, Jiaru and Kim, Yubin and Mao, Yuncong and others},
  journal={arXiv preprint arXiv:2611.02633},
  year={2026}
}

@article{erdogan2026whoshould,
  title={Who Should Know What? Empirical Information Design for Multi-Agent {LLM} Economies},
  author={Erdogan, Mete and Suzgun, Mirac and Pappu, Aneesh and Xu, Guowei and El, Batu and others},
  journal={arXiv preprint arXiv:2611.07667},
  year={2026}
}

@article{liu2026sciagentarena,
  title={Benchmarking {AI} Agents for Addressing Scientific Challenges Across Scales},
  author={Liu, Tianyu and Wang, Allen Xin and Panescu, Antonia and Chen, Lisa Xinyi and Long, Wenxin and others},
  journal={arXiv preprint arXiv:2606.12736},
  year={2026}
}

@article{wang2026firebench,
  title={{FIRE}-Bench: Evaluating {AI} Agents on the Rediscovery of Scientific Insights},
  author={Wang, Zhen and Bai, Fan and Luo, Zhongyan and Su, Jinyan and Sun, Kaiser and others},
  journal={arXiv preprint arXiv:2602.02905},
  year={2026}
}

@article{wang2026benchmarkaudit,
  title={Automated Benchmark Auditing for {AI} Agents and Large Language Models},
  author={Wang, Junlin and Bianchi, Federico and Zhu, Shang and Nie, Fan and Kwon, Yongchan and others},
  journal={arXiv preprint arXiv:2605.26079},
  year={2026}
}

@article{nie2026verification,
  title={One-Sided Verification Under Limited Expert Review},
  author={Nie, Fan and Ye, Haotian and Liu, Shurui and Wang, Zihao and Ermon, Stefano and Zou, James},
  journal={arXiv preprint arXiv:2610.18089},
  year={2026}
}

@article{zhu2026agentdebugx,
  title={AgentDebugX: An Open-Source Toolkit for Failure Observability, Attribution, and Recovery in {LLM} Agents},
  author={Zhu, Kunlun and Ye, Xuyan and Han, Zhiguang and Zhao, Yuchen and Li, Bingxuan and others},
  journal={arXiv preprint arXiv:2607.18754},
  year={2026}
}

\clearpage
\onecolumn
\appendix
\setcounter{secnumdepth}{1}
\titleformat{\section}{\sffamily\bfseries\fontsize{11}{13}\selectfont}{Appendix~\thesection\ \textbar}{0.4em}{}
\section{Theory and proofs}
\label{app:proof}

Throughout, $P(X_t \mid X_{t-1}, A_{t-1})$ is the transition model and $O^i(Y^i_t \mid A_{t-1}, X_t)$ agent $i$'s observation model of \cref{eq:filter}; where the joint action is fixed they are abbreviated $P(X_t \mid X_{t-1})$ and $P(Y^i_t \mid X_t)$, and $\mathcal{U}^i$ denotes the action set of agent $i$.

\begin{proposition}[Belief Sufficiency]
\label{prop:belief_sufficiency}
For each agent $i$, let $H_t^i = (Y_{1:t}^i, A_{1:t-1}, M_{1:t-1}^{-i \to i})$ denote its local history and let $B_t^i(X_t) = P(X_t \mid H_t^i)$ be its belief. Then $B_t^i$ is a sufficient statistic of $H_t^i$ for decision-making in the following sense:

For any policy $\pi^i$ and any measurable function of future trajectories, there exists a belief-based policy $\tilde{\pi}^i$ such that decisions conditioned on $H_t^i$ can be equivalently expressed as decisions conditioned only on $B_t^i$. In particular,
\[
P(X_{t+1:T}, Y_{t+1:T}^i \mid H_t^i, \pi^i)
=
P(X_{t+1:T}, Y_{t+1:T}^i \mid B_t^i, \tilde{\pi}^i).
\]
\end{proposition}
\begin{proof}
By the Markov property,
\[
P(X_{t+1} \mid H_t^i, A_t) = P(X_{t+1} \mid X_t, A_t), 
\quad
P(Y_{t+1}^i \mid X_{t+1}, H_t^i, A_t) = P(Y_{t+1}^i \mid X_{t+1}).
\]

Thus,
\[
P(X_{t+1}, Y_{t+1}^i \mid H_t^i, A_t)
=
\int
P(X_{t+1} \mid X_t, A_t)\,
P(Y_{t+1}^i \mid X_{t+1})\,
P(X_t \mid H_t^i)\, dX_t.
\]

Using $B_t^i(X_t) = P(X_t \mid H_t^i)$,
\[
P(X_{t+1}, Y_{t+1}^i \mid H_t^i, A_t)
=
\int
P(X_{t+1} \mid X_t, A_t)\,
P(Y_{t+1}^i \mid X_{t+1})\,
B_t^i(X_t)\, dX_t.
\]

Hence,
\[
P(X_{t+1}, Y_{t+1}^i \mid H_t^i, A_t)
=
P(X_{t+1}, Y_{t+1}^i \mid B_t^i, A_t),
\]
so all future distributions depend on $H_t^i$ only through $B_t^i$. Therefore,
\[
\pi^i(H_t^i) = \tilde{\pi}^i(B_t^i).
\]
\end{proof}

\begin{proposition}[Geometric Aggregation via Reverse KL Projection]
\label{prop:geometric_aggregation}
Let $\{B_t^i\}_{i=1}^N$ be a collection of belief distributions over $\mathcal{X}$, and let $\{w_t^{i \to j}\}_{i=1}^N$ be non-negative weights such that $\sum_{i=1}^N w_t^{i \to j} = 1$. Assume that all $B_t^i$ are strictly positive on a common support. Then the optimization
\[
\hat{B}_t^j
=
\arg\min_{B \in \mathcal{P}(\mathcal{X})}
\sum_{i=1}^N
w_t^{i \to j}
\mathrm{KL}\left(B \,\|\, B_t^i\right)
\]
admits a closed-form solution given by
\[
\hat{B}_t^j(x)
=
\frac{
\prod_{i=1}^N
\left(B_t^i(x)\right)^{w_t^{i \to j}}
}{
\int
\prod_{i=1}^N
\left(B_t^i(x')\right)^{w_t^{i \to j}}
\, dx'
}.
\]
\end{proposition}

\begin{proof}
Expanding the objective, we obtain
\[
\sum_{i=1}^N w_t^{i \to j} \mathrm{KL}(B \| B_t^i)
=
\int B(x)
\left[
\log B(x)
-
\sum_{i=1}^N w_t^{i \to j}\log B_t^i(x)
\right] dx.
\]

We minimize this functional subject to the normalization constraint $\int B(x)\,dx = 1$ using a Lagrangian:
\[
\mathcal{L}(B,\lambda)
=
\int B(x)\log B(x)\, dx
-
\int B(x)\sum_{i=1}^N w_t^{i \to j}\log B_t^i(x)\, dx
+
\lambda\left(\int B(x)\,dx - 1\right).
\]

Taking the functional derivative and applying the first-order optimality condition yields
\[
\frac{\delta \mathcal{L}}{\delta B(x)}
=
\log B(x) + 1
-
\sum_{i=1}^N w_t^{i \to j}\log B_t^i(x)
+
\lambda
= 0.
\]

Solving for $B(x)$ gives
\[
\log B(x)
=
\sum_{i=1}^N w_t^{i \to j}\log B_t^i(x)
-
(1+\lambda),
\]
and therefore
\[
B(x)
\propto
\exp\!\left(\sum_{i=1}^N w_t^{i \to j}\log B_t^i(x)\right)
=
\prod_{i=1}^N \left(B_t^i(x)\right)^{w_t^{i \to j}}.
\]

The normalization constant is obtained by enforcing $\int B(x)\,dx = 1$, completing the proof.

\end{proof}

\begin{corollary}[Consistency with centralized Bayesian aggregation]
\label{cor:centralized}
Suppose all agents share a prior $\pi_0$ over $\mathcal{X}$ and agent $i$'s belief is its posterior after conditionally independent evidence $Y^i$, $B^i(x) \propto \pi_0(x)\,P(Y^i\mid x)$. Let $B^\star(x) = P(x \mid Y^1,\dots,Y^N) \propto \pi_0(x)\prod_{i} P(Y^i\mid x)$ be the centralized posterior. Then
\begin{enumerate}[nosep,label=(\roman*)]
\item with uniform weights $w^{i\to j}=1/N$, the fused belief of \Cref{prop:geometric_aggregation} is $\hat B(x) \propto \pi_0(x)\big(\prod_i P(Y^i\mid x)\big)^{1/N}$, i.e.\ the centralized posterior with likelihood tempered by $1/N$;
\item the unnormalized pool $\hat B^\star(x) \propto \pi_0(x)^{1-N}\prod_{i} B^i(x)$ equals $B^\star$ exactly.
\end{enumerate}
In particular, for a uniform prior $\hat B \propto (B^\star)^{1/N}$, so uniform-weight fusion ranks hypotheses exactly as the centralized posterior does.
\end{corollary}

\begin{proof}
(i) Substituting $B^i \propto \pi_0 P(Y^i\mid\cdot)$ into \Cref{prop:geometric_aggregation} gives $\prod_i (\pi_0 P(Y^i\mid x))^{1/N} = \pi_0(x)\prod_i P(Y^i\mid x)^{1/N}$; the normalizers of the $B^i$ are constants in $x$ and cancel. (ii) $\prod_i B^i(x) \propto \pi_0(x)^N \prod_i P(Y^i\mid x)$, and multiplying by $\pi_0(x)^{1-N}$ yields $\pi_0(x)\prod_i P(Y^i\mid x) \propto B^\star(x)$. For a uniform prior, $\hat B \propto (B^\star)^{1/N}$ up to normalization, and $u\mapsto u^{1/N}$ is strictly increasing, so the ranking over $\mathcal{X}$ is preserved.
\end{proof}

\begin{proposition}[Information Gain Equivalence]
\label{prop:info_gain}
For any agent $i$ and action $a \in \mathcal{U}^i$, the mutual information between the next latent state and observation satisfies
\[
I(X_{t+1}; Y_{t+1}^i \mid a, H_t^i)
=
\mathbb{E}_{Y_{t+1}^i \sim P(\cdot \mid a, H_t^i)}
\left[
\mathrm{KL}\!\left(
B_{t+1}^i
\,\|\, 
B_t^{i,a}
\right)
\right],
\]
where
\[
B_t^{i,a}(x)
=
P(X_{t+1}=x \mid a, H_t^i)
\]
is the predictive belief before observing $Y_{t+1}^i$, and
\[
B_{t+1}^i(x)
=
P(X_{t+1}=x \mid Y_{t+1}^i, a, H_t^i)
\]
is the posterior belief after observing $Y_{t+1}^i$.
\end{proposition}

\begin{proof}
By definition of conditional mutual information,
\[
I(X_{t+1}; Y_{t+1}^i \mid a, H_t^i)
=
\mathbb{E}_{Y_{t+1}^i}
\left[
\mathrm{KL}\!\left(
P(X_{t+1} \mid Y_{t+1}^i, a, H_t^i)
\,\|\, 
P(X_{t+1} \mid a, H_t^i)
\right)
\right].
\]

Define
\[
B_{t+1}^i(x)
=
P(X_{t+1}=x \mid Y_{t+1}^i, a, H_t^i),
\quad
B_t^{i,a}(x)
=
P(X_{t+1}=x \mid a, H_t^i).
\]

Then
\[
I(X_{t+1}; Y_{t+1}^i \mid a, H_t^i)
=
\mathbb{E}_{Y_{t+1}^i \sim P(\cdot \mid a, H_t^i)}
\left[
\mathrm{KL}\!\left(
B_{t+1}^i
\,\|\, 
B_t^{i,a}
\right)
\right].
\]
\end{proof}

\begin{proposition}[Consistency of Particle Approximation]
\label{prop:particle_approximation}
Let $\mathcal{X}$ be a measurable space, and let $B_t^i$ denote the exact filtering distribution (belief) of agent $i$ at time $t$, defined by the Bayesian update
$
B_t^i(x)
\propto
P(Y_t^i \mid x)
\int P(x \mid x') B_{t-1}^i(x')\,dx'.
$
Let $\hat{B}_t^{i,K}$ be the particle approximation of $B_t^i$ defined by
$
\hat{B}_t^{i,K}
=
\sum_{k=1}^K w_t^{(k)} \delta_{X_t^{(k)}},
$
where $\{X_t^{(k)}, w_t^{(k)}\}_{k=1}^K$ are generated by the particle filtering procedure. Assume:
(i) the transition kernel $P(x \mid x')$ admits a density and is bounded,
(ii) the likelihood $P(Y_t^i \mid x)$ is bounded and strictly positive,
(iii) the weights are normalized such that $\sum_{k=1}^K w_t^{(k)} = 1$.
Then for any bounded measurable test function $\varphi : \mathcal{X} \to \mathbb{R}$,
\[
\lim_{K \to \infty}
\sum_{k=1}^K w_t^{(k)} \varphi(X_t^{(k)})
=
\int \varphi(x) B_t^i(x)\,dx
\quad \text{almost surely.}
\]

Equivalently, $\hat{B}_t^{i,K}$ converges weakly to $B_t^i$ as $K \to \infty$.
\end{proposition}

\begin{proof}
Let
\[
\hat{B}_{t-1}^{i,K}
=
\sum_{k=1}^K w_{t-1}^{(k)} \delta_{X_{t-1}^{(k)}}.
\]
The prediction step samples
\[
X_t^{(k)} \sim P(\cdot \mid X_{t-1}^{(k)}, A_{t-1}),
\]
which induces the empirical measure
\[
\tilde{B}_t^{i,K}
=
\frac{1}{K}\sum_{k=1}^K \delta_{X_t^{(k)}}.
\]
By the law of large numbers,
\[
\tilde{B}_t^{i,K}
\Rightarrow
\tilde{B}_t^i,
\quad
\tilde{B}_t^i(x)
=
\int P(x \mid x') B_{t-1}^i(x')\,dx'.
\]

The update step defines
\[
w_t^{(k)}
=
\frac{
w_{t-1}^{(k)} P(Y_t^i \mid X_t^{(k)})
}{
\sum_{j=1}^K w_{t-1}^{(j)} P(Y_t^i \mid X_t^{(j)})
}.
\]

For any bounded measurable $\varphi$,
\[
\sum_{k=1}^K w_t^{(k)} \varphi(X_t^{(k)})
=
\frac{
\sum_{k=1}^K w_{t-1}^{(k)} P(Y_t^i \mid X_t^{(k)}) \varphi(X_t^{(k)})
}{
\sum_{k=1}^K w_{t-1}^{(k)} P(Y_t^i \mid X_t^{(k)})
}.
\]

By the law of large numbers for weighted samples,
\[
\sum_{k=1}^K w_{t-1}^{(k)} P(Y_t^i \mid X_t^{(k)}) \varphi(X_t^{(k)})
\to
\int \varphi(x) P(Y_t^i \mid x)\tilde{B}_t^i(x)\,dx,
\]
\[
\sum_{k=1}^K w_{t-1}^{(k)} P(Y_t^i \mid X_t^{(k)})
\to
\int P(Y_t^i \mid x)\tilde{B}_t^i(x)\,dx.
\]

Hence,
\[
\sum_{k=1}^K w_t^{(k)} \varphi(X_t^{(k)})
\to
\frac{
\int \varphi(x) P(Y_t^i \mid x)\tilde{B}_t^i(x)\,dx
}{
\int P(Y_t^i \mid x)\tilde{B}_t^i(x)\,dx
}
=
\int \varphi(x) B_t^i(x)\,dx.
\]
\end{proof}

\end{document}